\pdfoutput=1
\documentclass[3p]{elsarticle}

\usepackage[T1]{fontenc}
\usepackage{amsmath,amsthm,mathtools}
\usepackage{newtxtext,newtxmath}
\usepackage{graphicx,booktabs,array,tabularx}
\usepackage{xcolor}
\usepackage{tikz}
\usetikzlibrary{arrows.meta,positioning,calc,fit,backgrounds}
\usepackage[shortlabels]{enumitem}
\usepackage{needspace}
\usepackage[hidelinks]{hyperref}
\graphicspath{{figures/}}
\biboptions{sort&compress}
\makeatletter
\def\ps@pprintTitle{\let\@oddhead\@empty\let\@evenhead\@empty\def\@oddfoot{}\let\@evenfoot\@oddfoot}
\makeatother

\newtheorem{theorem}{Theorem}
\newtheorem{lemma}{Lemma}
\newtheorem{proposition}{Proposition}
\newtheorem{corollary}{Corollary}
\theoremstyle{definition}
\newtheorem{definition}{Definition}
\newtheorem{assumption}{Assumption}
\theoremstyle{remark}
\newtheorem{remark}{Remark}

\renewcommand{\paragraph}[1]{\par\addvspace{0.6\baselineskip}\noindent\textbf{#1}\enspace\ignorespaces}


\newcommand{\R}{\mathbb{R}}
\newcommand{\Q}{\mathbb{Q}}
\newcommand{\Z}{\mathbb{Z}}
\newcommand{\sgnp}[2]{\lceil #1 \rfloor^{#2}}      %
\newcommand{\eps}{\varepsilon}
\newcommand{\gauge}[1]{N_{#1}}                     %
\newcommand{\rr}{\mathbf r}                        %
\newcommand{\Dil}[1]{\Lambda_{#1}}                 %
\newcommand{\Orth}[1]{O_{#1}}                      %
\newcommand{\cOrth}[1]{\overline{O}_{#1}}          %
\newcommand{\Filippov}{\mathcal K}                 %
\newcommand{\Lib}{\mathcal L}                      %
\newcommand{\assoc}[2]{\Phi_{#1}[#2]}              %
\newcommand{\Nzero}{\mathcal N_0}                  %
\newcommand{\adjset}{\mathcal S}                   %
\newcommand{\bvin}{b}                              %
\newcommand{\gainbox}{\mathcal B}                  %
\newcommand{\vtx}{\omega}                          %
\newcommand{\mvec}[1]{[y]_{#1}}                    %
\newcommand{\meas}{\operatorname{meas}}
\newcommand{\conv}{\operatorname{conv}}
\newcommand{\sign}{\operatorname{sign}}
\newcommand{\Sign}{\operatorname{Sign}}

\begin{document}

\begin{frontmatter}

\title{Automatic Discovery and Exact Certification of Lyapunov Functions for Homogeneous
Sliding-Mode Algorithms}

\author[shs,tug]{Martin Zapf\corref{cor}}
\ead{martin.zapf@siemens-healthineers.com}
\author[unam]{Jaime A.~Moreno}
\author[tug]{Martin Horn}
\cortext[cor]{Corresponding author.}
\affiliation[shs]{organization={Siemens Healthineers AG}, addressline={R\"ontgenstra{\ss}e 19--21},
  postcode={95478}, city={Kemnath}, country={Germany}}
\affiliation[tug]{organization={Institute of Automation and Control, Graz University of Technology},
  addressline={Inffeldgasse 21/B}, postcode={8010}, city={Graz}, country={Austria}}
\affiliation[unam]{organization={Instituto de Ingenier\'ia, Universidad Nacional Aut\'onoma de
  M\'exico}, addressline={Edificio 12, Circuito Exterior, Ciudad Universitaria}, postcode={04510},
  city={Mexico City}, country={Mexico}}

\begin{abstract}
We present a framework that finds Lyapunov functions for homogeneous sliding-mode algorithms
automatically and certifies them in exact arithmetic. The candidates are generalized forms whose
terms are drawn from a library derived from the vector field. One sum-of-squares program designs the function for a whole
box of gains, and an exact rational check turns the numerical solution into a stability proof for
every gain in the box and every measurable disturbance up to a given bound. To our knowledge, the
framework gives the first proof that Levant's differentiator of orders two and three is exact in
finite time at its standard tunings, which had been checked only by simulation. It also gives an
explicit continuously differentiable Lyapunov function for the twisting algorithm that, at the
chosen gains, covers every disturbance bound for which the algorithm is stable, and a Lyapunov
proof that the PID-like sliding-mode controller is finite-time stable at a published gain set and
its design disturbance bound. Further certificates cover super-twisting and continuous twisting.
\end{abstract}


\end{frontmatter}

\section{Introduction}\label{sec:intro}

Homogeneous sliding-mode controllers and differentiators compensate bounded matched
disturbances exactly and converge in finite time~\citep{Levant2005}. Whether such an algorithm
converges at given gains is usually settled with a Lyapunov function. These functions are
nonsmooth or contain fractional powers of the states. Their terms are chosen by hand, guided by
rules such as those of~\citep[Section~4]{SanchezMoreno2019}, one algorithm and often one gain set
at a time. Such
functions exist, for example, for the super-twisting
algorithm~\citep{MorenoOsorio2012,PolyakovPoznyak2009TAC,SeeberHorn2017}, the twisting algorithm under
disturbances~\citep{PolyakovPoznyak2009Automatica,SantiestebanFridmanMoreno2010,PolyakovPoznyak2012IMA,SanchezMoreno2014VSS},
the continuous twisting algorithm~\citep{TorresGonzalezSanchezFridmanMoreno2017}, the PID-like controller in the
nominal case or at suitably chosen gains~\citep{PerezVenturaMendozaAvilaFridman2021,Moreno2016VSS},
and Levant's differentiator, as smooth families with their own gain
conditions~\citep{CruzZavalaMoreno2016,CruzZavalaMoreno2019} and, for orders two and three, at
designed gains~\citep{Moreno2012CDC,OrtizRicardezSanchezMoreno2015,SanchezMorenoOrtizRicardez2016,SanchezCruzZavalaMoreno2018,PerezVentura2023}.

Candidates with few, hand-chosen terms also restrict the gains that can be certified, so gains
that are widely used in practice can lack a proof. Levant's arbitrary-order differentiator is the most
prominent example. Its standard tunings were selected by computer
simulation~\citep{Levant2003,LevantInstructions}, and its author notes that criteria for choosing
the parameters are lacking beyond order one~\citep{LevantInstructions}. %
A Lyapunov-based gain design for order two shows Levant's gains $(1.1,1.5,3)$ in simulation only,
next to its own certified gains~\citep[Section~VIII]{OrtizRicardezSanchezMoreno2015}. %
At order one, where the differentiator is the super-twisting algorithm, a Lyapunov proof at the
standard tuning appeared only in 2017~\citep{SeeberHorn2017}. For orders two and higher, we are
not aware of any proof at these gains, Lyapunov-based or otherwise, and the known Lyapunov family
and closed-form gain conditions do not cover them (Section~\ref{sec:levant:families}).

Lyapunov functions can also be computed. Sum-of-squares programs bound the settling times of
continuous finite-time stable systems~\citep{KisoleGargPeet2025}, and linear programs give
piecewise affine Lyapunov functions for differential inclusions~\citep{BaierGruneHafstein2012}. For homogeneous differential
inclusions, converse theorems guarantee smooth homogeneous Lyapunov
functions~\citep{NakamuraYamashitaNishitani2002},
\citep[Theorem~4.24]{BernuauEfimovPerruquettiPolyakov2014}, but not in explicit form; such functions
can be computed numerically~\citep{EfimovUshirobiraMorenoPerruquetti2018}, and for nominal
twisting and a quasi-continuous controller, locally Lipschitz ones have been computed from
simulated trajectories~\citep{MendozaAvilaEfimovUshirobiraMoreno2021}. For an extended super-twisting algorithm, a Lyapunov function has been obtained by
sum-of-squares programming, with its sign definiteness shown in spite of possibly inexact
numerical decompositions~\citep{SeeberReichhartingerHorn2018}.

Generalized forms~\citep{SanchezMoreno2014CDC,SanchezMoreno2019}, finite sums of products of
signed and absolute powers of the states, become polynomials on each orthant after a change of
variables, so that sum-of-squares programs can design their
coefficients~\citep{SanchezMoreno2019}. Their terms, however, are still chosen by hand, and
positivity rests on the numerical decomposition returned by the solver, without an exact
check~\citep[Section~6.1]{SanchezMoreno2019}. Exact certificates for generalized forms have been
obtained with P\'olya's theorem instead~\citep[Section~5.2]{SanchezMoreno2019},
\citep{SanchezMorenoOrtizRicardez2016,TorresGonzalezSanchezFridmanMoreno2017}.

In this paper, we automate the sum-of-squares construction of~\citep{SanchezMoreno2019} and make it
exact: the change of variables and, with it, a finite library of terms are derived from the
exponents of the vector field. One semidefinite program designs the function over this
library for a whole box of gains, and a check in exact rational arithmetic decides whether the
result is a proof. The contributions are the following.
\begin{itemize}[leftmargin=*,itemsep=2pt,topsep=2pt]
\item \emph{Construction of candidates} (Section~\ref{sec:construction}). The change of variables
  and the library of terms are derived from the vector field before any candidate is formed
  (Section~\ref{sec:construction:terms}), whereas earlier generalized-form designs start from
  hand-chosen terms. The design program builds
  on~\citep{SanchezMoreno2019,SanchezCruzZavalaMoreno2018,TorresGonzalezSanchezFridmanMoreno2017}.
\item \emph{Exact certification} (Section~\ref{sec:certification}). Finitely many checks in
  rational arithmetic, which absorb the numerical error into a positivity
  margin~\citep{Harrison2007,Lofberg2009}, prove stability for a whole box of gains
  (Theorem~\ref{thm:main}).
\item \emph{New Lyapunov functions} (Sections~\ref{sec:levant} and~\ref{sec:controllers}). To our
  knowledge, the first proofs that Levant's differentiator of orders two and three is exact in
  finite time at its standard tunings. Further, an explicit continuously differentiable Lyapunov
  function for the twisting algorithm that, at the chosen gains, covers every disturbance bound
  for which the algorithm is stable, and a Lyapunov proof that the PID-like controller is finite-time stable at a
  published gain set and its design disturbance bound.
\end{itemize}

The paper is organized as follows. Section~\ref{sec:problem} states the problem and recalls
generalized forms. Section~\ref{sec:construction} constructs candidates, and
Section~\ref{sec:certification} certifies them. Section~\ref{sec:example} illustrates both steps
on super-twisting. Sections~\ref{sec:levant} and~\ref{sec:controllers} apply the method to
Levant's differentiator and to three controllers, and Section~\ref{sec:conclusion} concludes.
Proofs are in \ref{app:proofs}, longer functions in \ref{app:listings}.

\section{Problem formulation and generalized forms}\label{sec:problem}

This section states the problem and recalls generalized forms and their associated
forms~\citep{SanchezMoreno2019}.

\subsection{Closed loop and problem statement}\label{sec:problem:loop}

\paragraph{Notation.} For $x\in\R$ and $a\ge0$, the signed power is
$\sgnp{x}{a}:=|x|^{a}\sign(x)$, with $|x|^{0}:=1$ and $\sign(0):=0$, so that
$\sgnp{x}{0}=\sign(x)$. The set-valued sign is $\Sign(x):=\{\sign(x)\}$ for $x\ne0$ and
$\Sign(0):=[-1,1]$. Integer weights $\rr=(r_1,\dots,r_n)\in\Z_{>0}^{n}$ define the dilation
$\Dil{\theta}x:=(\theta^{r_1}x_1,\dots,\theta^{r_n}x_n)$, $\theta>0$. A function $g$ is
\emph{$\rr$-homogeneous of degree $m$} if $g(\Dil{\theta}x)=\theta^{m}g(x)$ for all $x$ and
$\theta>0$, and a vector field $f$ is $\rr$-homogeneous of degree $\kappa$ if each component $f_i$
is $\rr$-homogeneous of degree $r_i+\kappa$.

\paragraph{Closed loop.} We study
\begin{equation}\label{eq:system}
  \dot x=f(x;\lambda)+\delta(t)\,\bvin,\qquad |\delta(t)|\le\delta_0,\qquad
  \bvin:=(0,\dots,0,1)^{\mathsf T},
\end{equation}
with a gain vector $\lambda\in\R^J$ and a measurable disturbance $\delta$. The field contains
\emph{relays}, terms $c\sgnp{x_i}{0}$, so it is discontinuous on the coordinate hyperplanes, and
solutions are understood in the sense of Filippov~\citep{Filippov1988}. For each sign vector
$s\in\{-1,1\}^n$, the relays are constant on the open \emph{orthant}
$\Orth{s}:=\{x:\ s_ix_i>0\ \text{for all}\ i\}$, with closure $\cOrth{s}$. The \emph{one-sided extension} $f_s$ replaces every factor $\sgnp{x_i}{0}$ of $f$ by
$s_i$, so $f_s$ is continuous on $\cOrth{s}$ and equals $f$ on $\Orth{s}$. The closed loop is
the differential inclusion
\begin{equation}\label{eq:inclusion}
  \dot x\in F(x):=\conv\bigl\{f_s(x;\lambda):\ s\in\adjset(x)\bigr\}+[-\delta_0,\delta_0]\,\bvin ,
\end{equation}
where $\adjset(x):=\{s:\ x\in\cOrth{s}\}$ is the set of orthants adjacent to $x$. Off the
coordinate hyperplanes, $F(x)=f(x;\lambda)+[-\delta_0,\delta_0]\bvin$; on a hyperplane
$x_i=0$, all relays on $x_i$ switch together: $F(x)$ consists of the convex combinations of the
$f_s(x;\lambda)$, $s\in\adjset(x)$, in each of which every factor $\sgnp{x_i}{0}$ equals $s_i$, plus
$[-\delta_0,\delta_0]\bvin$. We make one standing
assumption.

\begin{assumption}[Standing assumption]\label{ass:standing}
The field is $f(x;\lambda)=g_0(x)+\sum_{j=1}^{J}\lambda_jg_j(x)$ with real gains $\lambda_j$ and
fields $g_0,\dots,g_J$ that do not depend on $\lambda$. The
components of each $g_j$ are generalized forms (Definition~\ref{def:gf} below) with rational
coefficients, and each $g_j$ is $\rr$-homogeneous of degree $\kappa:=-r_n$.
\end{assumption}

The degree $\kappa=-r_n$ lets the disturbance, which acts on the last state, scale like $f_n$
under the dilation. The inclusion~\eqref{eq:inclusion} is the set-valued field
of~\citep[Appendix~A]{SanchezMoreno2019}, and every Filippov solution of~\eqref{eq:system}, under
every measurable disturbance with $|\delta(t)|\le\delta_0$, is a solution of~\eqref{eq:inclusion}
(Lemma~\ref{lem:vertex} in \ref{app:proofs}), that is, a locally absolutely continuous
function $x$ with $\dot x(t)\in F(x(t))$ for almost every $t$.

Certificates hold on a \emph{gain box} $\gainbox:=\prod_{j=1}^{J}[\ell_j,h_j]$ with rational
corners. A box describes uncertain gains, and it also handles
irrational ones: an irrational gain is enclosed in a rational bracket, such as $[2.121,2.122]$
for $\tfrac32\sqrt2$ (Section~\ref{sec:levant}), and a rational gain takes $\ell_j=h_j$.

\paragraph{Problem statement.} A $C^1$ function $V$ is a \emph{strict Lyapunov function}
for~\eqref{eq:inclusion} if it is positive definite and proper and
$\max_{v\in F(x)}\nabla V(x)\cdot v<0$ for every $x\ne0$. Stability notions, finite-time
stability among them, follow~\citep[Section~4 and Definition~5.2]{BernuauEfimovPerruquettiPolyakov2014}:
\emph{strong} means for every solution, and \emph{uniform} means, here, uniformly over initial
states in compact sets, since the inclusion already contains every disturbance. Our problem is
the following.
\emph{Given $f$, $\rr$, a gain box $\gainbox$ and a bound $\delta_0$, find an admissible
generalized form $V$ (Definition~\ref{def:gf}) and prove in exact arithmetic that it is a strict
Lyapunov function of~\eqref{eq:inclusion} for every gain in $\gainbox$.}

\subsection{Generalized forms}\label{sec:problem:gf}

We search over sums of products of signed and absolute powers.

\begin{definition}[Generalized form \citep{SanchezMoreno2019}]\label{def:gf}
A \emph{term} with exponent vector $a\in\Q_{\ge0}^{n}$ is a product
$t(x)=\prod_{i=1}^{n}\varphi_i(x_i)$ of \emph{absolute} factors $\varphi_i(x_i)=|x_i|^{a_i}$ and
\emph{signed} factors $\varphi_i(x_i)=\sgnp{x_i}{a_i}$; its weighted degree is $\sum_ir_ia_i$. A \emph{generalized form} (GF) of
degree $m$ is a finite sum $g=\sum_j\alpha_jt_j$ of terms of weighted degree $m$ with real
coefficients; it is $\rr$-homogeneous of degree $m$. A term is \emph{admissible} if $a_i\ge1$
for every signed factor and $a_i\in\{0\}\cup(1,\infty)$ for every absolute factor; a GF of
degree $m>\max_ir_i$ is admissible if all its terms are.
\end{definition}

Admissible terms are continuously differentiable. The bound $m>\max_ir_i$ makes the diagonal
terms $|x_i|^{m/r_i}$ admissible, and every positive definite GF contains them; these are the
conditions of~\citep[Section~4 and Lemmas~3 and~4]{SanchezMoreno2019}.

\paragraph{Decrease rate.} For an admissible GF $V$ of degree $m$, each $\partial_iV$ is a GF of
degree $m-r_i$, obtained term by term~\citep[Lemma~3]{SanchezMoreno2019}. For a field as in
Assumption~\ref{ass:standing}, the \emph{decrease rate} $W:=-\nabla V\cdot(f+\delta\bvin)$ at a
fixed gain and a fixed disturbance value is therefore a GF of degree $m+\kappa$
\citep[Corollary~1]{SanchezMoreno2019}.

\paragraph{Associated forms.} The central tool
of~\citep{SanchezMoreno2019} is a change of variables. On the orthant $\Orth{s}$, substitute
$x_i=s_iy_i^{\mu_i}$ with $y_i>0$ and positive integers $\mu_i$. Then $|x_i|^{a}=y_i^{\mu_ia}$
and $\sgnp{x_i}{a}=s_iy_i^{\mu_ia}$, so a term with exponent vector $a$ becomes the monomial
$y_1^{\mu_1a_1}\cdots y_n^{\mu_na_n}$, times $s_i$ for each signed factor. If all these
exponents are integers for the terms of $g$, $\mu$ is a \emph{lift} for $g$, and
\begin{equation}\label{eq:assoc}
  \assoc{s}{g}(y):=g\bigl(s_1y_1^{\mu_1},\dots,s_ny_n^{\mu_n}\bigr),\qquad y\in\R^n_{>0},
\end{equation}
is a polynomial in $y$, which extends to all of $\R^n$: the \emph{associated form} of $g$ on $s$. If
$\mu=k\rr$ with $k>0$, every term of degree $m$ lifts to a monomial of degree $km$, so
$\assoc{s}{g}$ is a homogeneous polynomial, a \emph{form}, of degree $km$. The terms of an
admissible $V$ are continuous, so $\assoc{s}{V}$ also gives $V$ on the boundary of $\Orth{s}$,
at $y_i=0$. Hence an admissible $V$ is positive definite if and only if its $2^n$ associated
forms are positive on $\R^n_{\ge0}\setminus\{0\}$~\citep[Lemma~8]{SanchezMoreno2019}.

\paragraph{Sums of squares.} Positivity of a form $\Phi$ of even degree $d$ is certified by a
\emph{Gram matrix}. Let $\mvec{d/2}$ be the vector of all monomials of degree $d/2$ in $y$. If
$\Phi(y)-\eps\sum_iy_i^{d}=\mvec{d/2}^{\mathsf T}Q\,\mvec{d/2}$ with a margin $\eps>0$ and a
symmetric positive semidefinite matrix $Q\succeq0$, then a factorization of $Q$ writes
$\Phi-\eps\sum_iy_i^{d}$ as a sum of squares, so $\Phi\ge\eps\sum_iy_i^{d}>0$ on
$\R^n\setminus\{0\}$. Matching coefficients makes this identity linear in $Q$ and in the
coefficients of $\Phi$, so searching for both is a semidefinite program (SDP).

\section{Construction of Lyapunov function candidates}\label{sec:construction}

\begin{figure}[b]
\centering
\includegraphics[width=\textwidth]{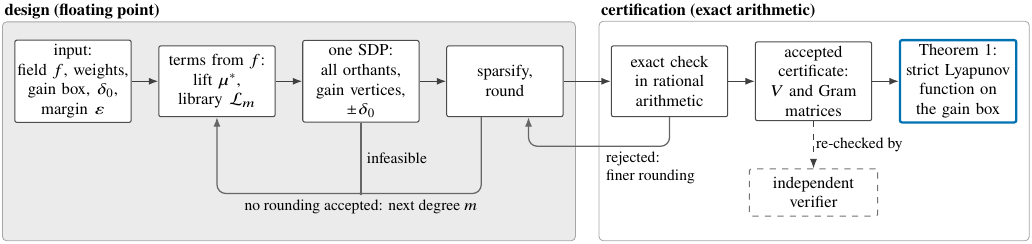}
\caption{The framework. Gray: design in floating point (Section~\ref{sec:construction}); white:
  certification in exact rational arithmetic (Section~\ref{sec:certification}); SDP:
  semidefinite program. Floating-point errors can cause a rejection, never a false acceptance.}
\label{fig:pipeline}
\end{figure}

Figure~\ref{fig:pipeline} shows the procedure. A lift and, at each degree $m$, a finite
library of terms are derived from the vector field (Section~\ref{sec:construction:terms}). One semidefinite
program designs $V$ and its decrease over this library (Section~\ref{sec:construction:sdp}). The
degree is raised until a candidate is accepted, and each solution is sparsified and rounded
(Section~\ref{sec:construction:loop}). The user supplies the field, the weights, the gain box and
the bound $\delta_0$, and chooses the margin $\eps$ and the degrees to try; everything else
follows from these. %

\subsection{Lift and term library}\label{sec:construction:terms}

Computing the lift from a given candidate~\citep[Lemma~6]{SanchezMoreno2019} does not suit a
search: every new exponent may refine the lift and enlarge every polynomial of the program. We
therefore fix the lift first, from the vector field alone. For $f$ as in
Assumption~\ref{ass:standing}, let $k^\ast$ be the smallest even positive integer for which
$k^\ast r_ia$ is an even integer for every $i$ and every exponent $a$ of $x_i$ in the terms of $f$,
and put $\mu^\ast:=k^\ast\rr$.

\begin{definition}[Lattice and library]\label{def:library}
The \emph{lattice} consists of the exponent vectors $a\in\Q_{\ge0}^{n}$ with
$\mu^\ast_ia_i\in2\Z$ for every $i$. For an integer $m>\max_ir_i$, the \emph{library} $\Lib_m$
consists of the $n$ diagonal terms $|x_i|^{m/r_i}$ and of all admissible terms of degree $m$ with
at least two positive exponents and exponent vector in the lattice.
\end{definition}

The lattice keeps exactly the exponents of $V$ that $\mu^\ast$ maps to even integers; this
makes the library finite and, with the choice of $k^\ast$, every associated form even.

\begin{lemma}[Lifted forms]\label{lem:lift}
Let Assumption~\ref{ass:standing} hold, let $m>\max_ir_i$ be an integer,
$V\in\operatorname{span}\Lib_m$, $\sigma\in\{-1,1\}$ and $W=-\nabla V\cdot(f+\sigma\delta_0\bvin)$
at any gains. On every orthant $s$, the associated forms $\assoc{s}{V}$ and $\assoc{s}{W}$ under
$\mu^\ast$ are polynomials with even exponents only, homogeneous of the degrees $k^\ast m$ and
$k^\ast(m+\kappa)$. Each of them is therefore nonnegative on $\R^n_{\ge0}$ if and only if it is
nonnegative on $\R^n$.
\end{lemma}

For $V$, the lemma is the even lift of~\citep[Lemma~5.3]{SanchezCruzZavalaMoreno2018}
and~\citep[Section~5.3]{SanchezMoreno2019}, here applied to a whole library.

\subsection{Semidefinite design program}\label{sec:construction:sdp}

The coefficients of $V$ enter the associated forms of $V$ and of its decrease rates linearly,
so one SDP can design positivity and decrease together. At one gain point without
disturbance, this is the program of~\citep[Section~5.3]{SanchezMoreno2019}; here it runs over %
the library fixed by $f$ and covers every vertex of the gain box and both disturbance extremes
at once, as~\citep[eq.~(27)]{SanchezCruzZavalaMoreno2018} does for the two extremes (see
also~\citep[Section~4.2]{TorresGonzalezSanchezFridmanMoreno2017}).

Fix a degree $m$ and a margin $\eps>0$. Write $V_\alpha=\sum_{t\in\Lib_m}\alpha_tt$ and
$W_\alpha^{\vtx,\sigma}=-\nabla V_\alpha\cdot\bigl(f(\cdot;\vtx)+\sigma\delta_0\bvin\bigr)$ for
vertices $\vtx$ of $\gainbox$ and $\sigma\in\{-1,1\}$, and lift them with $\mu^\ast$ to the degrees
$d_V:=k^\ast m$ and $d_W:=k^\ast(m+\kappa)$ (Lemma~\ref{lem:lift}). The \emph{design problem}
asks for $\alpha$ and Gram matrices such that
\begin{equation}\label{eq:design}
\begin{aligned}
  \assoc{s}{V_\alpha}(y)-\eps\textstyle\sum_iy_i^{d_V}&=\mvec{d_V/2}^{\mathsf T}Q_s\,\mvec{d_V/2},
  & Q_s&\succeq0,\\
  \assoc{s}{W_\alpha^{\vtx,\sigma}}(y)-\eps\textstyle\sum_iy_i^{d_W}
  &=\mvec{d_W/2}^{\mathsf T}Q_s^{\vtx,\sigma}\,\mvec{d_W/2},
  & Q_s^{\vtx,\sigma}&\succeq0,
\end{aligned}
\end{equation}
for every orthant $s$, vertex $\vtx$ and $\sigma\in\{-1,1\}$, with the coefficient of
$|x_1|^{m/r_1}$ set to one to fix the scale. Matching coefficients turns~\eqref{eq:design} into one
semidefinite feasibility program in $\alpha$ and the Gram matrices, which we solve with
MOSEK~\citep{MOSEK}. Constraints at the vertices and at $\pm\delta_0$ suffice for the whole box
and disturbance interval, because at a fixed state the decrease rate is affine in the gains and in
the disturbance value (Claim~B in \ref{app:proofs}). Any positive margin gives a proof
once the certificate is accepted; a larger margin makes~\eqref{eq:design} harder to satisfy but
leaves more room for the numerical error that the exact check must absorb. %

\subsection{Degree search, sparsification and rounding}\label{sec:construction:loop}

The degrees $m=\max_ir_i+1,\max_ir_i+2,\dots$ are tried in turn, up to a chosen limit, and the
loop stops at the first accepted candidate (Figure~\ref{fig:pipeline}). The worked example of
Section~\ref{sec:example} runs this loop from the lowest degree; the runs reported in
Sections~\ref{sec:levant} and~\ref{sec:controllers} start at degrees chosen from earlier runs. %

A solution of~\eqref{eq:design} typically uses most terms of the library. Reweighted $\ell_1$
minimization over the cross-term coefficients~\citep{CandesWakinBoyd2008} proposes a sequence of
smaller supports, the sets of terms with nonzero coefficients; each is re-solved at the margin
$\eps$, and the smallest feasible one is kept. After each solve, the weight of a cross term $t_j$
becomes the Euclidean norm of the coefficients that $t_j$ contributes to the associated forms,
divided by $|\alpha_j|+10^{-3}\max_i|\alpha_i|$; the iteration stops when three
consecutive solves give the same support, after at most eight solves. %
To obtain short coefficients, we then round them to dyadic rationals, whose denominators are powers of two, with an increasing number of significant
binary digits, and keep the shortest rounding that the exact check accepts. The Gram matrices of
the design are kept if the margin absorbs the rounding, and otherwise recomputed with $V$ fixed, %
by small SDPs, possibly at a smaller margin; either way, the printed function is itself certified.
If no rounding is accepted, the next degree is tried. A search that ends without an accepted
certificate proves nothing about the existence of a Lyapunov function (Section~\ref{sec:conclusion}).

\section{Exact certification}\label{sec:certification}

The design of Section~\ref{sec:construction} is computed in floating-point arithmetic.
This section states when its result can be regarded as a proof.

\subsection{Gram witnesses in exact arithmetic}\label{sec:certification:gram}

A Gram matrix returned by a floating-point solver satisfies neither the coefficient identity
nor semidefiniteness exactly. Lemma~\ref{lem:gram} below absorbs both errors into the margin.
This approach follows~\citep{Harrison2007,Lofberg2009,RouxVoroninSankaranarayanan2018} and
has been used for discrete-time polynomial systems~\citep{DevadzeMagronStreif2025}.

Fix an even integer $d>0$, a margin $\eps\in\Q_{>0}$ and a form $\Phi\in\Q[y_1,\dots,y_n]$ of
degree $d$ with even exponents only, as is every associated form in this paper
(Lemma~\ref{lem:lift}). A \emph{Gram witness} for $\Phi$ is a symmetric rational matrix $Q$
indexed by the exponent vectors $\gamma$ of the monomials of degree $d/2$. Its residual
$E:=\Phi-\eps\sum_iy_i^{d}-\mvec{d/2}^{\mathsf T}Q\,\mvec{d/2}$ has rational coefficients, and
$\|E\|_1$ is the sum of their absolute values. Let $\hat Q$ be $Q$ with the entries
$(\gamma,\gamma')$, $\gamma-\gamma'\notin2\Z^n$, set to zero. Such an entry contributes only to
the monomial $y^{\gamma+\gamma'}$, which has an odd exponent and is absent from $\Phi$, and
$\hat Q$ splits into blocks by the parity of the exponents, the sign-symmetry reduction
of~\citep{Lofberg2009}.

\begin{lemma}[Positivity from an inexact Gram matrix]\label{lem:gram}
If $\hat Q\succeq0$ and $\|E\|_1<\eps$, then $\Phi(y)\ge(\eps-\|E\|_1)\sum_iy_i^{d}$ for all
$y\in\R^n$.
\end{lemma}

The lemma holds for every rational $Q$, however it was obtained: the solver only proposes $Q$,
and both conditions are decided exactly. Numerical errors can therefore cause a rejection, but
never the acceptance of a form that is not positive. The \emph{exact check} implements
Lemma~\ref{lem:gram} in rational arithmetic: it reads every entry of $Q$ as the dyadic rational
it represents, computes $E$ exactly and decides $\hat Q\succeq0$ block by block, by exact %
$LDL^{\mathsf T}$ factorizations over~$\Q$, with the largest remaining diagonal entry as pivot: a
negative pivot rejects, and a zero pivot requires the remaining block to vanish. %

\subsection{Certificates and main result}\label{sec:certification:main}

\begin{definition}[Certificate]\label{def:certificate}
Let Assumption~\ref{ass:standing} hold. A \emph{certificate} for~\eqref{eq:inclusion} consists
of
\begin{itemize}[leftmargin=*,itemsep=1pt,topsep=2pt]
\item an integer $m>\max_ir_i$ and a GF $V\in\operatorname{span}\Lib_m$ with rational
  coefficients;
\item a gain box $\gainbox$ with rational corners, a bound $\delta_0\in\Q_{\ge0}$ and a margin
  $\eps\in\Q_{>0}$;
\item for $V$ and for each decrease rate
  $W^{\vtx,\sigma}:=-\nabla V\cdot\bigl(f(\cdot;\vtx)+\sigma\delta_0\bvin\bigr)$, $\vtx$ a vertex
  of $\gainbox$ and $\sigma\in\{-1,1\}$, and for each of the $2^n$ orthants, a Gram witness for
  the associated form under $\mu^\ast$.
\end{itemize}
The certificate is \emph{accepted} if every witness satisfies the conditions of
Lemma~\ref{lem:gram} at the margin $\eps$.
\end{definition}

Since $V$, $\delta_0$, the vertices and the coefficients of the fields $g_j$ are rational, each
$W^{\vtx,\sigma}$ is a GF with rational coefficients, and the exact check computes it from the
equations of the system.

\Needspace{9\baselineskip}%
\begin{theorem}[Certified Lyapunov function]\label{thm:main}
Let Assumption~\ref{ass:standing} hold and let a certificate with gain box $\gainbox$ be
accepted. Then, for every real gain vector $\lambda\in\gainbox$, the following hold
for~\eqref{eq:inclusion}, whose solutions include every Filippov solution of~\eqref{eq:system}
under every measurable disturbance with $|\delta(t)|\le\delta_0$.
\begin{enumerate}[(i)]
\item $V$ is a strict Lyapunov function for~\eqref{eq:inclusion}.
\item The origin is strongly globally uniformly finite-time stable, and there is $c_0>0$, which does
  not depend on $\lambda\in\gainbox$, with
  $\frac{d}{dt}V(x(t))\le-c_0V(x(t))^{(m+\kappa)/m}$ almost everywhere along every solution.
\end{enumerate}
\end{theorem}

The proof (\ref{app:proofs}) rests on three facts: each accepted witness bounds $V$ or a
decrease rate from below on a closed orthant (Lemma~\ref{lem:gram}); the decrease rate is affine
in the gains and the disturbance, so bounds at the vertices of
$\gainbox\times[-\delta_0,\delta_0]$ hold on the whole box and interval; and, as
in~\citep[Appendix~A]{SanchezMoreno2019}, $F(x)$ is the convex hull of the finitely many points
$f_s(x;\lambda)\pm\delta_0\bvin$, so these bounds hold on all of $F(x)$. Homogeneity then gives
(ii)~\citep{BhatBernstein2005,Levant2005,BernuauEfimovPerruquettiPolyakov2014}.

\paragraph{Independent verification.} A second program, the \emph{independent verifier}, written
with the Python standard library only, rebuilds the decrease rates from the
equations of the system, repeats the check and accepts every certificate reported in this paper.

\subsection{Exact scaling and symmetry}\label{sec:certification:reuse}

A certificate holds for one gain box and one bound $\delta_0$. The scaling $x\mapsto qx$, $q>0$,
of all states by one factor carries its conclusions to other gains and bounds without a new check,
because it preserves all signs and maps generalized forms to generalized forms with the same
terms. Unlike the dilation $\Dil{\theta}$, under which the inclusion is invariant up to a rescaling
of time, it changes the gains and the bound.

\begin{proposition}[Exact scaling]\label{prop:scaling}
Let $f$ be a field as in Assumption~\ref{ass:standing} with fixed gains, but with real
coefficients that need not be rational, and let $q>0$. The field
$\tilde f(\tilde x):=q\,f(\tilde x/q)$ has the terms of $f$, with the coefficient of a term with
exponent vector $a$ multiplied by $q^{1-|a|}$, $|a|:=\sum_ia_i$. Let $\tilde F$ be the right-hand side
of~\eqref{eq:inclusion} for $\tilde f$ and the bound $q\delta_0$. Then $x(\cdot)$
solves~\eqref{eq:inclusion} if and only if $qx(\cdot)$ solves $\dot{\tilde x}\in \tilde F(\tilde x)$,
on the same time axis. If a GF $V$ is a strict Lyapunov function for $\tilde F$, then
$V(q\,\cdot)$, a GF with the same terms, satisfies all conclusions of Theorem~\ref{thm:main}
for $F$.
\end{proposition}

The exact check thus runs at one scale, where the coefficients are rational, and the conclusions
of Theorem~\ref{thm:main} transfer to the scaled function without a check of its own, even when
its coefficients are irrational. The same scaling underlies the gain scaling of Levant's
differentiator~\citep[Proposition~4]{Levant2003} and the scaling of continuous
twisting~\citep{TorresGonzalezSanchezFridmanMoreno2017}; Section~\ref{sec:levant} uses it to cover
every Lipschitz constant with one certificate.

\paragraph{Symmetry.} If the one-sided fields are odd, $f_{-s}(-x;\lambda)=-f_s(x;\lambda)$, as for
every field in this paper, then $F(-x)=-F(x)$, and $V(-x)$ is a strict Lyapunov function whenever
$V$ is. So is the \emph{even part} $V_{\mathrm e}(x):=\frac12\bigl(V(x)+V(-x)\bigr)$, which keeps
the terms of $V$ with an even number of signed factors and drops the others. %
\begin{proposition}[Even part]\label{prop:even}
Let Assumption~\ref{ass:standing} hold and let $f_{-s}(-x;\lambda)=-f_s(x;\lambda)$ for every
orthant $s$, every $x\in\cOrth{s}$ and every $\lambda$. If a certificate with the function $V$ is
accepted, then averaging its witnesses over the orthants $s$ and $-s$, with the disturbance
extremes exchanged for the decrease rates, gives an accepted certificate with the function
$V_{\mathrm e}$ and the same gain box, bound and margin.
\end{proposition}
For odd fields, the library can therefore be restricted to its even terms without loss; this
roughly halves it, and the orthants $s$ and $-s$ then give the same associated forms, for the
decrease rates with the disturbance extremes exchanged. The design program nevertheless keeps the
full library, since Assumption~\ref{ass:standing} does not require odd fields.
The printed functions of this paper are even, and the dense functions of
Sections~\ref{sec:levant} and~\ref{sec:controllers} with a disturbance, which are not, are reported
by their even parts, with the certificates of Proposition~\ref{prop:even}. %

\section{Example: the super-twisting algorithm}\label{sec:example}

This section applies Sections~\ref{sec:construction} and~\ref{sec:certification} to the
super-twisting algorithm at its standard tuning.

\begin{figure}[b]
\centering
\includegraphics[width=\textwidth]{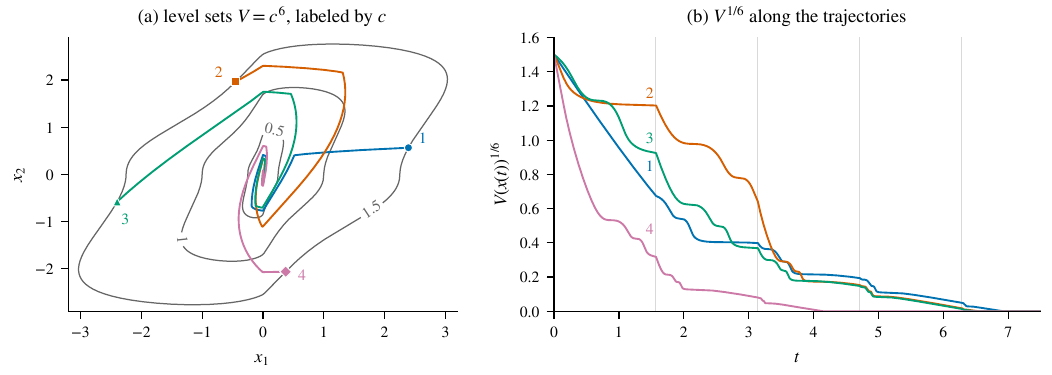}%
\caption{Super-twisting~\eqref{eq:sta} at $(\lambda_1,\lambda_2)=(3/2,11/10)$
under the disturbance $\delta(t)=\sign(\sin2t)$, and the certified function~\eqref{eq:sta-V}.
(a)~Level sets $V=c^6$; trajectories 1 to 4
start on the level set $c=1.5$ (markers). (b)~$V^{1/6}$ along these trajectories (2 and 3 merge).
By Theorem~\ref{thm:main}(ii), its slope is bounded above by a negative constant, so it reaches
zero in finite time; its nearly flat stretches end when the disturbance switches sign (gray
lines). Explicit Euler integration with step $2\cdot10^{-5}$; an illustration, not part of the
proof.}
\label{fig:sta}
\end{figure}

\paragraph{System.} The super-twisting algorithm
\begin{equation}\label{eq:sta}
  \dot x_1=-\lambda_1\sgnp{x_1}{1/2}+x_2,\qquad
  \dot x_2=-\lambda_2\sgnp{x_1}{0}+\delta(t),\qquad |\delta(t)|\le\delta_0,
\end{equation}
is $\rr$-homogeneous of degree $\kappa=-1$ for $\rr=(2,1)$, its gains enter affinely and the
disturbance acts on the last state, of weight $1=-\kappa$; so Assumption~\ref{ass:standing}
holds. It is also Levant's differentiator of order one in error coordinates
(Section~\ref{sec:levant}). For the Lipschitz constant $L=1$, its standard tuning is
$(\lambda_1,\lambda_2)=(3/2,11/10)$, with $\delta_0=1$ (recursive gains $(1.1,1.5)$,
Table~\ref{tab:tunings}). The
inclusion~\eqref{eq:inclusion} reads $\dot x_1=-\lambda_1\sgnp{x_1}{1/2}+x_2$,
$\dot x_2\in-\lambda_2\Sign(x_1)+[-\delta_0,\delta_0]$.

\begin{remark}[Ceiling]\label{rem:ceiling}
If $0\in F(\bar x)$ for some $\bar x\ne0$, no $C^1$ function satisfies
$\max_{v\in F(\bar x)}\nabla V(\bar x)\cdot v<0$, because $v=0$ gives $0$. For
super-twisting, $\bar x=(\xi,\lambda_1\xi^{1/2})$ with $\xi>0$ gives
$f(\bar x)=(0,-\lambda_2)$, so the disturbance value $\delta=\lambda_2$ creates an
equilibrium. Every certificate therefore needs $\delta_0<\lambda_2$, and we call $\lambda_2$ the
\emph{ceiling}.
\end{remark}

\paragraph{Library.} In~\eqref{eq:sta}, $x_1$ appears with the exponents $1/2$ and $0$ and $x_2$
with the exponent $1$; $k^\ast=2$ maps them to the even integers $2$, $0$ and $2$, so
$\mu^\ast=(4,2)$. The lattice requires $a_1\in\frac12\Z$ and $a_2\in\Z$. At $m=6$, the
degree found below, the cross terms have $(a_1,a_2)\in\{(\tfrac52,1),(2,2),(\tfrac32,3),(1,4)\}$; the lattice point
$(\tfrac12,5)$ is not admissible. An exponent $1$ admits only a signed factor and an exponent
above $1$ both kinds, so these pairs give $2+4+4+2=12$ cross terms. With the two diagonal terms %
$|x_1|^3$ and $|x_2|^6$, the library has $14$ terms.

\paragraph{Design.} The gain box is a single point. The solver reports the %
program~\eqref{eq:design} infeasible at $m=3$, $4$ and $5$, a numerical verdict for this library, and
feasible at $m=6$ with
$\eps=10^{-6}$. At $m=6$ it has $14$ coefficients, one of them fixed, and $12$ Gram matrices: on %
each orthant, one of size $7$ for $V$ (degree $12$) and two of size $6$ for $W$ (degree $10$). %
Sparsification reduces the design to five terms, and rounding the coefficients to seven %
significant binary digits gives the admissible generalized form %
\begin{equation}\label{eq:sta-V}
  V(x)=|x_1|^{3}+\tfrac{43}{1024}\,|x_2|^{6}-\tfrac{29}{16}\,\sgnp{x_1}{2}\,\sgnp{x_2}{2}
  +\tfrac{111}{64}\,|x_1|^{3/2}\,|x_2|^{3}-\tfrac{17}{32}\,x_1\,\sgnp{x_2}{4},
\end{equation}
the shortest rounding that the check accepts at this margin. %

\paragraph{Certification.} Under $\mu^\ast$, the associated form of~\eqref{eq:sta-V} on the
orthant $s$ is
\begin{equation}\label{eq:sta-assoc}
  \assoc{s}{V}(y)=y_1^{12}+\tfrac{43}{1024}\,y_2^{12}-\tfrac{29}{16}\,s_1s_2\,y_1^{8}y_2^{4}
  +\tfrac{111}{64}\,y_1^{6}y_2^{6}-\tfrac{17}{32}\,s_1s_2\,y_1^{4}y_2^{8}.
\end{equation}
Since $V$ is even, only $s_1s_2$ enters, and the four orthants give two forms of degree $12$. All associated forms
have even exponents only, so each Gram matrix splits by the parity of the exponents into blocks %
of sizes $4$ and $3$ for $V$ and $3$ and $3$ for $W$ (Section~\ref{sec:certification:gram}). The %
exact check accepts one witness for $V$ and two for $W$ on each orthant, and the largest residual
$\|E\|_1$ is below $4\times10^{-7}\eps$. By Theorem~\ref{thm:main}, \eqref{eq:sta-V} is a strict Lyapunov function
of~\eqref{eq:sta} at the standard tuning under every measurable disturbance with
$|\delta(t)|\le1$, and the origin is finite-time stable. Figure~\ref{fig:sta} shows its level
sets and its decrease along trajectories under a discontinuous disturbance.

\begin{remark}[Convex functions]\label{rem:convex}
The sublevel sets of~\eqref{eq:sta-V} are not convex (Figure~\ref{fig:sta}(a)). %
Convexity can be required in the design. For an admissible GF $V=\sum_j\alpha_jt_j$ with exponent
vectors $a_j$, on every open orthant,
\[
  \operatorname{diag}(x)\,\nabla^2V(x)\,\operatorname{diag}(x)
  =\sum_j\alpha_j\,t_j(x)\,\bigl(a_ja_j^{\mathsf T}-\operatorname{diag}(a_j)\bigr),
\]
which is linear in the coefficients and contains only the terms of $V$. Under the lift, the
quadratic form of the right-hand side in a vector $v\in\R^n$ is, on each orthant, a polynomial in
$(y,v)$. If these $2^n$ polynomials are sums of squares, then $V$ is convex on every closed orthant
and, being continuously differentiable, convex on $\R^n$. The condition adds Gram matrices and
constraints that are linear in $\alpha$ to~\eqref{eq:design}, and it is proved afterwards in exact
arithmetic, with rational Gram matrices that satisfy the coefficient identity exactly. For
super-twisting at the tuning and bound of this section, a convex function of degree $7$ with ten
terms is certified in this way, and for the twisting algorithm~\eqref{eq:twisting} at the gains of
Section~\ref{sec:controllers:twisting} and $\delta_0=2047/4096$, one of degree $5$ with six terms.
Both are in the repository named under Data availability, each with a certificate in the sense of
Definition~\ref{def:certificate} and a certificate of convexity.

Convexity matters for sampled implementations. If $V$ is a convex strict Lyapunov function and
$x^{+}=x+Tv$ with $v\in F(x^{+})$, $x^{+}\ne0$ and $T>0$, then
$V(x)\ge V(x^{+})+\nabla V(x^{+})\cdot(x-x^{+})=V(x^{+})-T\,\nabla V(x^{+})\cdot v>V(x^{+})$,
so $V$ decreases along the implicit Euler discretization of~\eqref{eq:inclusion} for every step.
This argument carries Lyapunov functions with convex sublevel sets over to implicit
discretizations~\citep[Theorem~5]{EfimovPolyakovLevantPerruquetti2017},
\citep[Lemma~5]{BrogliatoPolyakovEfimov2020}, \citep[Lemma~6.2]{SeeberAndritsch2025}; it is not
pursued here.
\end{remark}

\section{Levant's differentiator at its standard tunings}\label{sec:levant}

Levant's differentiator~\citep{Levant1998}, in its arbitrary-order form~\citep{Levant2003},
recovers a signal and its first $k$ derivatives exactly in finite time when the $k$th derivative
is Lipschitz. In practice, it is used with one of two gain sequences selected by simulation. This
section proves it exact in finite time at both, for orders one to three (Theorem~\ref{thm:levant}),
and shows why the smooth Lyapunov family of~\citep{CruzZavalaMoreno2019} cannot reach these
gains. For order four, only the case without disturbance is certified.

\subsection{Differentiator and error inclusion}\label{sec:levant:inclusion}

As in~\citep{Levant2003}, $f_0$ denotes the signal. The differentiator of order $k$ has $n=k+1$ states
$z_0,\dots,z_{n-1}$, and $z_i$ estimates $f_0^{(i)}$. With gains $\lambda_1,\dots,\lambda_n>0$ and
the Lipschitz constant $L$ of $f_0^{(n-1)}$, its non-recursive form reads
\begin{equation}\label{eq:levant-diff}
  \dot z_{i-1}=-\lambda_iL^{i/n}\sgnp{z_0-f_0(t)}{(n-i)/n}+z_i\quad(i=1,\dots,n-1),\qquad
  \dot z_{n-1}=-\lambda_nL\sgnp{z_0-f_0(t)}{0},
\end{equation}
with solutions in the sense of Filippov. Levant states the gains recursively, with positive parameters
$\hat\lambda_0,\dots,\hat\lambda_{n-1}$~\citep[eq.~(5)]{LevantLivneYu2017}. Eliminating the
auxiliary variables of the recursive form gives~\eqref{eq:levant-diff} with
\begin{equation}\label{eq:levant-conversion}
  \lambda_1=\hat\lambda_{n-1},\qquad
  \lambda_i=\hat\lambda_{n-i}\,\lambda_{i-1}^{(n-i)/(n-i+1)}\quad(i=2,\dots,n),
\end{equation}
so the relay gain is $\lambda_n=\hat\lambda_0$; this conversion is stated without proof
in~\citep{LevantLivneYu2017}, and we prove it in \ref{app:proofs}. The two
standard tunings are the recursive sequences $(1.1,1.5,2,3,5,\dots)$
\citep{LevantInstructions,LevantLivneYu2017} and $(1.1,1.5,3,5,8,\dots)$
\citep[Section~7.1]{Levant2003}, \citep{Levant2005}, which we call a and b. Order $k$ uses their
first $k+1$ entries, so a and b coincide at order one (Table~\ref{tab:tunings}).

\begin{table}[b]
\centering\footnotesize
\caption{The standard tunings of Levant's differentiator of order $k$ ($n=k+1$ states): the
recursive gains and the non-recursive gains~\eqref{eq:levant-conversion}. At order two,
$\tfrac32\sqrt2\approx2.1213$ and $\tfrac32\sqrt3\approx2.5981$.}\label{tab:tunings}
\renewcommand{\arraystretch}{1.4}%
\begin{tabular}{@{}c c l l@{}}
\toprule
Order & Tuning & Recursive $(\hat\lambda_0,\dots,\hat\lambda_{n-1})$ & Non-recursive $(\lambda_1,\dots,\lambda_n)$ \\
\midrule
$1$ & a, b & $(1.1,\,1.5)$ & $(\tfrac32,\ \tfrac{11}{10})$ \\
$2$ & a & $(1.1,\,1.5,\,2)$ & $(2,\ \tfrac32\sqrt2,\ \tfrac{11}{10})$ \\
$2$ & b & $(1.1,\,1.5,\,3)$ & $(3,\ \tfrac32\sqrt3,\ \tfrac{11}{10})$ \\
$3$ & a & $(1.1,\,1.5,\,2,\,3)$ & $(3,\ 2\cdot3^{2/3},\ \tfrac32\cdot\sqrt2\cdot3^{1/3},\ \tfrac{11}{10})$ \\
$3$ & b & $(1.1,\,1.5,\,3,\,5)$ & $(5,\ 3\cdot5^{2/3},\ \tfrac32\cdot\sqrt3\cdot5^{1/3},\ \tfrac{11}{10})$ \\
$4$ & a & $(1.1,\,1.5,\,2,\,3,\,5)$ & $(5,\ 3\cdot5^{3/4},\ 2\cdot3^{2/3}\cdot\sqrt5,\ \tfrac32\cdot\sqrt2\cdot3^{1/3}\cdot5^{1/4},\ \tfrac{11}{10})$ \\
\bottomrule
\end{tabular}
\end{table}

Let $\mathcal F_L$ be the class of signals that are $n-1$ times differentiable with $f_0^{(n-1)}$
Lipschitz with constant $L$, and write $\bar f_0:=(f_0,\dot f_0,\dots,f_0^{(n-1)})$. The differentiator
is \emph{exact in finite time} if, for every $f_0\in\mathcal F_L$, every solution satisfies
$z(t)=\bar f_0(t)$ for all $t\ge T$, with $T$ bounded on bounded sets of $z(0)-\bar f_0(0)$,
uniformly in $f_0$. The estimation errors are driven by the disturbance $-f_0^{(n)}$, bounded by
$L$. For $L=1$ they obey the \emph{error inclusion}
\begin{equation}\label{eq:levant}
  \dot e_i=-\lambda_i\sgnp{e_1}{(n-i)/n}+e_{i+1}\ \ (i<n),\qquad
  \dot e_n\in-\lambda_n\Sign(e_1)+[-\delta_0,\delta_0],
\end{equation}
with $\delta_0=1$. This is the inclusion~\eqref{eq:inclusion} of a field that is homogeneous of
degree $\kappa=-1$ for $\rr=(n,\dots,1)$, with affine gains and the disturbance on the last
state, so Assumption~\ref{ass:standing} holds. For $n=2$ it is the super-twisting
algorithm~\eqref{eq:sta}.

\begin{lemma}[Error inclusion]\label{lem:levant-inclusion}
Let $L>0$ and $\lambda_1,\dots,\lambda_n>0$. If $f_0\in\mathcal F_L$ and $z$
solves~\eqref{eq:levant-diff}, then the error $e:=z-\bar f_0$, with components
$e_i=z_{i-1}-f_0^{(i-1)}$, solves~\eqref{eq:levant} with the gains $\lambda_iL^{i/n}$ and
$\delta_0=L$, and with $\delta_0=0$ if $f_0^{(n)}=0$ almost everywhere.
\end{lemma}

Exactness in finite time thus follows from uniform finite-time stability of~\eqref{eq:levant}
with the gains $\lambda_iL^{i/n}$ and $\delta_0=L$, and exact scaling covers every $L$ with one
certificate.

\begin{corollary}[Scaling in the Lipschitz constant]\label{cor:levant-scaling}
Let $L,L_0>0$ and $q:=L_0/L$. The map $e\mapsto qe$ takes the solutions of~\eqref{eq:levant} with
the gains $\lambda_iL^{i/n}$ and $\delta_0=L$ onto those with the gains $\lambda_iL_0^{i/n}$ and
$\delta_0=L_0$, on the same time axis. If a certificate with the function $V_0$ and a gain box
containing these gains is accepted for the latter, then $V_0(qe)$ satisfies the conclusions of
Theorem~\ref{thm:main} for the former. The same holds with $\delta_0=0$ on both sides.
\end{corollary}

This is Proposition~\ref{prop:scaling} with this $q$: the factor $q^{1-|a|}$ is $q^{i/n}$ for the
$i$th gain, $1$ for $e_{i+1}$ and $q$ for the relay and the bound. Certifying at some $L_0\ne1$
can make the floating-point design easier to solve; it does not change the result.

\Needspace{10\baselineskip}%
\subsection{Finite-time exactness at the standard tunings}\label{sec:levant:result}

\begin{theorem}[Levant's differentiator at its standard tunings]\label{thm:levant}
Let $k\in\{1,2,3\}$ and let $(\lambda_1,\dots,\lambda_n)$, $n=k+1$, be either standard tuning of
order $k$ (Table~\ref{tab:tunings}). For every $L>0$, the differentiator~\eqref{eq:levant-diff}
with these gains is exact in finite time for every signal whose $k$th derivative is Lipschitz
with constant $L$. For $k=2$, the same holds for every recursive tuning $(1.1,1.5,c)$ with
$2\le c\le3$.
\end{theorem}

\begin{proof}
The proof is computer-assisted. For each order and tuning, a certificate of~\eqref{eq:levant}
with the gains $\lambda_iL_0^{i/n}$ and $\delta_0=L_0$ is accepted, with $L_0=1/16$ at order three
and $L_0=1$ otherwise, and with irrational %
gains enclosed in rational brackets; for $k=2$, a further certificate covers a gain box that
contains every tuning $(1.1,1.5,c)$, $2\le c\le3$ (below). By Theorem~\ref{thm:main}, each
inclusion is uniformly finite-time stable. Corollary~\ref{cor:levant-scaling} carries this to the
gains $\lambda_iL^{i/n}$ and $\delta_0=L$ for every $L>0$. By Lemma~\ref{lem:levant-inclusion},
the error of every solution of~\eqref{eq:levant-diff}, for every $f_0\in\mathcal F_L$, solves this
inclusion; it therefore stays bounded, so every maximal solution is defined on $[0,\infty)$, and
its error vanishes after a time that is bounded on bounded sets of initial errors, uniformly
in $f_0$.
\end{proof}

\begin{figure}[b]
\centering
\includegraphics{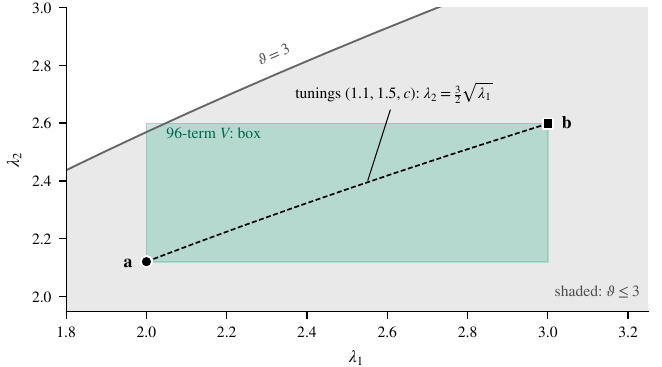}%
\caption{Order two of Levant's differentiator at the full bound $\delta_0=1$, in the plane of
the non-recursive gains $(\lambda_1,\lambda_2)$ at $\lambda_3=11/10$. The recursive tunings
$(1.1,1.5,c)$, among them a ($c=2$) and b ($c=3$), lie on the dashed curve
$\lambda_2=\tfrac32\sqrt{\lambda_1}$, where $\vartheta=\lambda_2^2/(\lambda_1\lambda_3)=45/22$
(Section~\ref{sec:levant:families}). The $29$-term function is certified at a and b, the
$96$-term function on the whole box (green). Shaded: $\vartheta\le3$, where no member of the
family of~\citep{CruzZavalaMoreno2019} is a Lyapunov function, even without disturbance
(Proposition~\ref{prop:czm}). At $\delta_0=1$, \eqref{eq:czm-necessary} requires
$\vartheta>63/11\approx5.7$, which excludes the whole window.}
\label{fig:levant-gains}
\end{figure}

\paragraph{Order one.} For $L=1$, the certified function is~\eqref{eq:sta-V} of
Section~\ref{sec:example} with $x=e$; for general $L$, it is $V(e/L)$ %
(Corollary~\ref{cor:levant-scaling} with $L_0=1$). As a controller, this is
super-twisting~\eqref{eq:sta} at $(\lambda_1,\lambda_2)=(1.5\sqrt L,1.1L)$, gains that violate %
the sufficient conditions of~\citep{MorenoOsorio2012,PolyakovPoznyak2009TAC}. Stability at these
gains was proved in~\citep{SeeberHorn2017,SeeberHorn2018}, with a piecewise-defined Lyapunov
function for absolutely continuous disturbances~\citep{SeeberHorn2017}; $V(e/L)$ covers every
measurable disturbance bounded by $L$, absolutely continuous or not.

\paragraph{Order two.} One function of degree $8$ with $29$ terms is certified at both tunings
(Table~\ref{tab:list-levant2}), with the irrational middle gain $\lambda_2$ enclosed in
$[2.121,2.122]$ and $[2.598,2.599]$. A second function, of degree $11$, which uses all $96$ even terms of the library, is %
certified on the whole box $\gainbox=[2,3]\times[2.121,2.599]\times\{1.1\}$
(Figure~\ref{fig:levant-gains}). Since
$2.121<\tfrac32\sqrt2$ and $\tfrac32\sqrt3<2.599$, this box contains the gains
$(c,\tfrac32\sqrt c,1.1)$ of every tuning $(1.1,1.5,c)$ with $2\le c\le3$, which proves the last
statement of Theorem~\ref{thm:levant}.

\paragraph{Order three.} Each tuning has its own function of degree $9$, which uses all $83$ %
even terms of the library. Both are certified at $L_0=1/16$, that is, for the gains $\lambda_i/2^i$
and the bound $\delta_0=1/16$, and Corollary~\ref{cor:levant-scaling} transfers them exactly.

\paragraph{Order four, without disturbance.} For $\delta_0=0$, a function of degree $11$ that uses %
all $507$ terms of the library is certified at tuning a. By Lemma~\ref{lem:levant-inclusion} and
Corollary~\ref{cor:levant-scaling}, the differentiator of order four at tuning a is exact in
finite time for every polynomial signal of degree at most four, for every $L>0$. No bound
$\delta_0>0$ is certified at this order, so exactness for signals whose fourth derivative is
Lipschitz remains open (Section~\ref{sec:conclusion}).

\subsection{Comparison with a smooth Lyapunov family}\label{sec:levant:families}

The ratio $\vartheta:=\lambda_{n-1}^2/(\lambda_{n-2}\lambda_n)$ of the non-recursive gains, with
$\lambda_0:=1$ (a convention, not the recursive gain $\hat\lambda_0$), explains why known conditions miss the standard tunings.
By~\eqref{eq:levant-conversion}, $\vartheta=\hat\lambda_1^2/\hat\lambda_0$ for every $L$, which is
$(3/2)^2/1.1=45/22\approx2.05$ at both standard tunings and every order, since both begin with
$\hat\lambda_0=1.1$ and $\hat\lambda_1=1.5$. The closed-form conditions of~\citep[Theorem~2]{Seeber2023} %
require $\vartheta$ to exceed a constant larger than~$8$, and the smooth Lyapunov family of~\citep{CruzZavalaMoreno2019}, which the
sum-of-squares design of~\citep{SanchezCruzZavalaMoreno2018} uses, requires $\vartheta>3$ at
orders two and higher, even without disturbance, as we show now.

The family of~\citep{CruzZavalaMoreno2019} consists of smooth functions for every order, defined
in the scaled errors $e_i/\lambda_{i-1}$, with a degree parameter $\bar p\ge2n-1$
and weights $\beta_1,\dots,\beta_n>0$ \citep[eqs.~(2) to~(4)]{CruzZavalaMoreno2019}. With
it,~\citep[Theorem~1]{CruzZavalaMoreno2019} proves that suitable gains exist for every order,
and~\citep[Section~7]{SanchezCruzZavalaMoreno2018} notes that it certifies only part of the
stabilizing gains. Testing a member at the point $(0,\dots,0,\zeta)$, where only two of its
partial derivatives are nonzero, makes this precise. There, the relay and the disturbance act on
$e_n$ at full strength and can make the member grow, while only the coupling through $e_{n-1}$
makes it decrease; in the scaled errors, the coupling scales with $\lambda_{n-1}/\lambda_{n-2}$ and the relay with
$\lambda_n/\lambda_{n-1}$, so their ratio $\vartheta$ must be large.

\begin{proposition}[Necessary condition]\label{prop:czm}
Let $n\ge2$. If a member of the family of~\citep{CruzZavalaMoreno2019}, in its scaled errors
$e_i/\lambda_{i-1}$, with parameters $\bar p$ and $\beta_1,\dots,\beta_n$ is a strict Lyapunov
function of~\eqref{eq:levant} with the bound $\delta_0$, then
\begin{equation}\label{eq:czm-necessary}
  \vartheta\ >\ \Bigl(1+\frac{\delta_0}{\lambda_n}\Bigr)\Bigl(\bar p-2+\frac{\beta_n}{\beta_{n-1}}\Bigr)
  \ >\ \Bigl(1+\frac{\delta_0}{\lambda_n}\Bigr)(2n-3).
\end{equation}
\end{proposition}

For orders two and higher, $2n-3\ge3>45/22$, so no member is a Lyapunov function at a standard
tuning, even without disturbance. Gain designs within the family come close to this bound: for
order two and $\delta_0=1$, the sum-of-squares design
of~\citep{SanchezCruzZavalaMoreno2018} uses $\beta_i=1$ and $\bar p=5$ and returns %
$(\lambda_1,\lambda_2,\lambda_3)=(3.1,5,1.01)$, with $\vartheta\approx7.985$, while %
\eqref{eq:czm-necessary} requires $\vartheta>7.96$. A failed necessary condition excludes a
family, not stability: the standard tunings are stable (Theorem~\ref{thm:levant}), but a proof
needs functions outside this family.

\section{Twisting, continuous twisting and the PID-like controller}\label{sec:controllers}

For twisting, continuous twisting and the PID-like controller of the double integrator, the
framework returns Lyapunov functions from the closed-loop equations, the
weights, the gains and the disturbance bound; Table~\ref{tab:results} lists them with those
of Sections~\ref{sec:example} and~\ref{sec:levant}. All three closed loops satisfy
Assumption~\ref{ass:standing}: they are homogeneous of degree $\kappa=-1$, their gains enter
affinely and the disturbance acts on the last state; for continuous twisting and the PID-like
controller, this holds after a change of variables in the integral state. Every certificate below is
accepted, so by Theorem~\ref{thm:main} the origin is strongly globally uniformly finite-time
stable under every measurable disturbance up to the certified bound. %

\subsection{Twisting}\label{sec:controllers:twisting}

Under a bounded matched disturbance, the twisting
algorithm~\citep{Levant1993} with $c_1>c_2>0$ gives the closed loop
\begin{equation}\label{eq:twisting}
  \dot x_1=x_2,\qquad
  \dot x_2=-c_1\sgnp{x_1}{0}-c_2\sgnp{x_2}{0}+\delta(t),\qquad |\delta(t)|\le\delta_0,
\end{equation}
with $\rr=(2,1)$. Its ceiling is $c_1-c_2$: at $(\xi,0)$, $\xi>0$, the relay value
$-1\in\Sign(0)$ on $x_2$ and the disturbance value $c_1-c_2$ give $\dot x=0$. Finite-time
convergence under $c_1-c_2>\delta_0$ and $c_2>\delta_0$ is classical
\citep[Theorem~2]{Levant1993}. We choose the gains $(c_1,c_2)=(2,3/2)$, at which both conditions
reduce to $\delta_0<1/2$; the ceiling shows this to be necessary as well, so the stability region
in $\delta_0$ is known exactly there. The framework returns the
five-term function %
\begin{equation}\label{eq:twisting-V}
  V(x)=|x_1|^{5/2}+\tfrac{9}{128}\,|x_2|^{5}+\tfrac{15}{32}\,\sgnp{x_1}{2}\,x_2
  +\tfrac{5}{4}\,|x_1|^{3/2}\,|x_2|^{2}-\tfrac{3}{8}\,x_1\,\sgnp{x_2}{3},
\end{equation}
certified at $\delta_0=2047/4096=1/2-2^{-12}$, which is $2047/2048$ of the ceiling. Exact root
counting by Sturm sequences (\ref{app:proofs}) extends this to every $\delta_0<1/2$.

\begin{proposition}[Twisting below the ceiling]\label{prop:twisting}
For every $0\le\delta_0<1/2$, \eqref{eq:twisting-V} is a strict Lyapunov function
of~\eqref{eq:twisting} with $(c_1,c_2)=(2,3/2)$, and the origin is strongly globally uniformly
finite-time stable.
\end{proposition}

Lyapunov functions are known for all gains with $c_1-c_2>\delta_0$ and $c_2>\delta_0$,
but, to our knowledge, none of these is continuously differentiable: the functions
of~\citep[Theorem~3]{PolyakovPoznyak2009Automatica} and~\citep[Theorem~5.1]{PolyakovPoznyak2012IMA}
equal $|x_1|/4$ and $\sqrt{|x_1|}$, respectively, on the $x_1$-axis and are %
therefore not differentiable at the origin, the four-term function of~\citep[Theorem~2]{SantiestebanFridmanMoreno2010}
is not differentiable on the line $x_1=0$, and the piecewise-defined function
of~\citep[Theorem~3.1]{SanchezMoreno2014VSS} is not differentiable on either axis. Smooth
Lyapunov functions exist by converse theorems~\citep{NakamuraYamashitaNishitani2002},
\citep[Theorem~4.24]{BernuauEfimovPerruquettiPolyakov2014}, but not in explicit form. By %
contrast, \eqref{eq:twisting-V} is explicit and continuously differentiable. It is certified at
$(c_1,c_2)=(2,3/2)$, where it covers every bound for which twisting is stable
(Proposition~\ref{prop:twisting}). By
Proposition~\ref{prop:scaling}, $V(x/q)$ is a strict Lyapunov function at %
$(c_1,c_2)=q\,(2,3/2)$ for every bound below $q/2$, $q>0$.

\subsection{Continuous twisting}\label{sec:controllers:cta}

The continuous twisting
algorithm~\citep{TorresGonzalezSanchezFridmanMoreno2017} controls the plant $\dot x_1=x_2$,
$\dot x_2=u+\rho(t)$, with a Lipschitz disturbance $\rho$, by
$u=-k_1\sgnp{x_1}{1/3}-k_2\sgnp{x_2}{1/2}+\eta$ and the discontinuous integral action
$\dot\eta=-k_3\sgnp{x_1}{0}-k_4\sgnp{x_2}{0}$. With $x_3:=\eta+\rho$ and $\delta:=\dot\rho$,
which exists almost everywhere because $\rho$ is Lipschitz, the
closed loop is
\begin{equation}\label{eq:cta}
  \dot x_1=x_2,\qquad
  \dot x_2=-k_1\sgnp{x_1}{1/3}-k_2\sgnp{x_2}{1/2}+x_3,\qquad
  \dot x_3=-k_3\sgnp{x_1}{0}-k_4\sgnp{x_2}{0}+\delta(t),
\end{equation}
with $|\delta(t)|\le\delta_0$ and $\rr=(3,2,1)$. For $k_3>k_4\ge0$, its ceiling is $k_3-k_4$: at
$(\xi,0,k_1\xi^{1/3})$, $\xi>0$, the same relay value and the disturbance value $k_3-k_4$ give
$\dot x=0$. We take the gain set G1 $=(25,15,2.3,1.1)$
of~\citep[Table~1]{TorresGonzalezSanchezFridmanMoreno2017}, whose ceiling is $1.2$ and for which
a Lyapunov function is known at $\delta_0=1$~\citep[Section~4.3]{TorresGonzalezSanchezFridmanMoreno2017}. %
The framework certifies $\delta_0=1$ with nine terms (Table~\ref{tab:list-cta}) and $\delta_0=1.199$, which is $1199/1200$ of %
the ceiling, with all $52$ even terms of the library. Unlike twisting, continuous twisting %
does not need $k_4>\delta_0$: the bound $1.199$ exceeds $k_4=1.1$. As soon as
$\delta_0\ge k_4$, the disturbance $\delta=k_4\sgnp{x_2}{0}$ cancels the relay on $x_2$, so
the inclusion~\eqref{eq:inclusion} contains the closed loop without this relay. In twisting, the relay
on $x_2$ is the only damping term, and without it $c_1|x_1|+\tfrac12x_2^2$ is constant along
solutions; hence the condition $c_2>\delta_0$. In continuous twisting, the term
$-k_2\sgnp{x_2}{1/2}$ damps as well, and the certificate at $\delta_0=1.199$ covers the closed loop
without the relay on $x_2$, which has the structure of the PID-like controller below. At G1, the
certified bound comes close to the ceiling $k_3-k_4$, at which the two relays together balance the
disturbance. %

\subsection{PID-like controller}\label{sec:controllers:pid}

The discontinuous integral controller
of~\citep[Theorem~3]{Moreno2016VSS} with integral action on $x_1$ alone, that is, continuous
twisting without the relay on $x_2$, is studied as the PID-like continuous sliding-mode controller
in~\citep{PerezVenturaMendozaAvilaFridman2021}. Its closed loop is~\eqref{eq:cta} with $k_4=0$
\citep[system~(3)]{PerezVenturaMendozaAvilaFridman2021}. With
$|\dot\rho|\le\Delta$, its gains are $k_1=\lambda_1\Delta^{2/3}$, $k_2=\lambda_2\Delta^{1/2}$ and
$k_3=\lambda_3\Delta$ \citep[Remark~1 and Section~4]{PerezVenturaMendozaAvilaFridman2021}. We certify the
first of the two published sets~\citep[Table~1]{PerezVenturaMendozaAvilaFridman2021}, D1, %
$(\lambda_1,\lambda_2,\lambda_3)=(2.7,5.345,1.1)$, at its design bound $\Delta=\delta_0=1$,
with a function of degree $7$ and $21$ terms
(Table~\ref{tab:list-pid}). By Proposition~\ref{prop:scaling}, $V(x/\Delta)$ then covers every
$\Delta>0$. The original work gives a Lyapunov function for the nominal case and treats the
disturbed case by a compactness argument, below a bound that is not computed
\citep{PerezVenturaMendozaAvilaFridman2021}. The smooth Lyapunov function
of~\citep{Moreno2016VSS} is shown to decrease for $k_2$ sufficiently large and $k_3$ and the
disturbance bound sufficiently small; no numerical gains are certified there. Neither result %
gives a Lyapunov proof at D1 and its design disturbance bound; the certificate does.

\begin{table}[t]
\centering\footnotesize
\caption{Lyapunov functions found and certified by the framework: certified disturbance bound
$\delta_0$, homogeneity degree $m$ and number of terms of $V$. Levant's differentiator: $L>0$ is the Lipschitz constant of the $k$th derivative
of the signal; Table~\ref{tab:tunings} gives the non-recursive gains. Twisting: one function for
every bound below the ceiling (Proposition~\ref{prop:twisting}). The margins, residuals, Gram
matrix sizes and verification times of all certificates are tabulated in the repository named
under Data availability.}\label{tab:results}%
\setlength{\tabcolsep}{5pt}
\begin{tabular}{@{}l l l r r@{}}
\toprule
Algorithm & Gains & $\delta_0$ & $m$ & Terms \\
\midrule
\multicolumn{5}{@{}l}{\itshape Levant's differentiator of order $k$, recursive gains $(\hat\lambda_0,\dots,\hat\lambda_k)$}\\
$k=1$ (super-twisting) & $(1.1,1.5)$ & $L$ & $6$ & $5$ \\ %
$k=2$, tunings a and b & $(1.1,1.5,c)$, $c\in\{2,3\}$ & $L$ & $8$ & $29$ \\ %
$k=2$, all tunings between & $(1.1,1.5,c)$, $2\le c\le3$ & $L$ & $11$ & $96$ \\ %
$k=3$, tuning a & $(1.1,1.5,2,3)$ & $L$ & $9$ & $83$ \\ %
$k=3$, tuning b & $(1.1,1.5,3,5)$ & $L$ & $9$ & $83$ \\ %
$k=4$, tuning a & $(1.1,1.5,2,3,5)$ & $0$ & $11$ & $507$ \\ %
\addlinespace
\multicolumn{5}{@{}l}{\itshape Controllers of the double integrator}\\
Twisting, $(c_1,c_2)$ & $(2,1.5)$ & every $\delta_0<1/2$ & $5$ & $5$ \\ %
Continuous twisting, $(k_1,\dots,k_4)$ & $(25,15,2.3,1.1)$ & $1$ & $5$ & $9$ \\ %
 & $(25,15,2.3,1.1)$ & $1.199$ & $9$ & $52$ \\ %
PID-like, $(\lambda_1,\lambda_2,\lambda_3)$ & $(2.7,5.345,1.1)$ & $1$ & $7$ & $21$ \\ %
\bottomrule
\end{tabular}
\end{table}

\section{Conclusion}\label{sec:conclusion}

For homogeneous sliding-mode algorithms, the framework turns a numerical search over a
library derived from the vector field into Lyapunov proofs that can be re-checked in exact arithmetic. At Levant's
standard tunings, it proves the differentiator of orders two and three exact in finite time for
every Lipschitz constant, where no member of the smooth family of~\citep{CruzZavalaMoreno2019}
can (Theorem~\ref{thm:levant} and Proposition~\ref{prop:czm}). The same procedure, without
change, gives an explicit continuously differentiable Lyapunov function for twisting under
bounded disturbances that covers every bound below the ceiling at the chosen gains
(Proposition~\ref{prop:twisting}), and it certifies continuous twisting at $1199/1200$ of its
ceiling and the PID-like controller at a published gain set and its design disturbance bound.

\paragraph{Limitations.} Assumption~\ref{ass:standing} does not cover non-homogeneous algorithms, unmatched or multi-channel
disturbances, or fields that are not generalized forms, such as quasi-continuous controllers, and,
apart from Remark~\ref{rem:convex}, nothing is claimed about sampled implementations or measurement noise. A failed search proves
nothing: the solver may miss a feasible degree, and terms off the lattice are never searched;
no certified degree or support is claimed to be minimal. %
Covering a gain box, approaching a ceiling or adding states makes the functions dense, up to
every term of the library; such functions are certificates, but they do not explain why the
algorithm is stable. Exact arithmetic dominates the cost, which grows quickly with the number of %
states: run single-threaded in Python~3.12 on an Arm Linux workstation, the exact check takes %
less than a minute with two or three states, a few minutes with four (order three) and
about ten hours with five (order four).

\paragraph{Open problems.} Two problems remain open: Levant's differentiator of order four and
higher at the full disturbance bound, and whether a generalized-form Lyapunov function always
exists with terms on the lattice of Section~\ref{sec:construction:terms}.
By~\citep[Theorem~3]{SanchezMoreno2019}, if a generalized-form Lyapunov function exists, then one
with sum-of-squares associated forms exists as well; whether it can be taken on the lattice is
not known.

\section*{Data availability}
\addcontentsline{toc}{section}{Data availability}
The certificates of all functions in this paper, with their exact coefficients and Gram
matrices, the independent verifier, a manifest that maps every result to its certificate, gains,
margins and verifier command, a table of margins and verification times, the configuration of
every design, and the code that designs and certifies the functions are available in the GitHub
repository \url{https://github.com/MartinZapf/GF-Lyapunov}, at commit \texttt{4e505fb}. The
repository also holds the two convex functions of Remark~\ref{rem:convex}, with their
certificates and the verifier of convexity. Re-running
a design needs the semidefinite solver MOSEK; the verifiers need only Python. %

\section*{Declaration of generative AI and AI-assisted technologies in the manuscript preparation process}
During the preparation of this work the authors used the large language models Claude Opus~4.8,
Claude Opus~5 and Claude Opus~5.5 (Anthropic) in order to assist with software development and
with the refinement of the manuscript. After using these tools, the authors reviewed and edited
the content as needed and take full responsibility for the content of the published article.

\Needspace{12\baselineskip}%
\appendix
\setcounter{table}{0}%
\renewcommand{\theHtable}{B.\arabic{table}}%
\section{Proofs}\label{app:proofs}

\setcounter{lemma}{0}\renewcommand{\thelemma}{A.\arabic{lemma}}%
\renewcommand{\theHlemma}{A.\arabic{lemma}}%
\begin{lemma}[Filippov solutions]\label{lem:vertex}
Let Assumption~\ref{ass:standing} hold and fix a real gain vector $\lambda$. For every
$x\in\R^n$, the Filippov regularization of $f(\cdot;\lambda)$ at $x$ is
$\conv\{f_s(x;\lambda):\ s\in\adjset(x)\}$. Hence every Filippov solution of~\eqref{eq:system},
under every measurable disturbance with $|\delta(t)|\le\delta_0$, is a solution
of~\eqref{eq:inclusion}.
\end{lemma}

\begin{proof}
Filippov's regularization of a field $f$ is
\[
  \Filippov[f](x):=\bigcap_{\eps'>0}\ \bigcap_{\meas(\mathcal N)=0}
  \overline{\conv}\,f\bigl(B(x,\eps')\setminus\mathcal N\bigr),
\]
where $B(x,\eps')$ is the open ball of radius $\eps'$ about $x$ and the second intersection runs
over all Lebesgue null sets $\mathcal N$ \citep{Filippov1988,PadenSastry1987}; the coordinate
hyperplanes form the null set $\Nzero:=\bigcup_i\{x:\ x_i=0\}$.
Fix $x$, write $f=f(\cdot;\lambda)$, and let $C_x:=\conv\{f_s(x):\ s\in\adjset(x)\}$. Near $x$, a
point outside the null set $\Nzero$ keeps the sign of every nonzero $x_i$, so it lies in
$\Orth{s}$ for some $s\in\adjset(x)$, where $f=f_s$. As the finitely many $f_s$ are continuous
on $\cOrth{s}$, for every $\varrho>0$ there is $\eps'>0$ with
$f(B(x,\eps')\setminus\Nzero)\subseteq C_x+\varrho\,\overline B(0,1)$, a closed convex set; hence
$\Filippov[f](x)\subseteq C_x$. Conversely, let $s\in\adjset(x)$, $\eps'>0$ and $\mathcal N$ a
null set. The open set $\Orth{s}\cap B(x,\eps')$ is nonempty and has positive measure, so it
contains points of $\Orth{s}\setminus\mathcal N$ arbitrarily close to $x$, at which $f=f_s$ is
arbitrarily close to $f_s(x)$. Hence $f_s(x)$ lies in every closed convex hull intersected
in $\Filippov[f](x)$, and $C_x\subseteq\Filippov[f](x)$. Finally, the term $\delta(t)\bvin$ does
not depend on $x$, so it commutes with Filippov's regularization~\citep{PadenSastry1987}:
$\Filippov[f+\delta(t)\bvin](x)=C_x+\delta(t)\bvin\subseteq F(x)$ whenever $|\delta(t)|\le\delta_0$.
\end{proof}

Under Assumption~\ref{ass:standing}, $F$ is upper semicontinuous with nonempty, compact and convex
values~\citep{Filippov1988}, and it is $\rr$-homogeneous of degree~$\kappa$,
$F(\Dil{\theta}x)=\theta^{\kappa}\Dil{\theta}F(x)$~\citep[Proposition~4.23]{BernuauEfimovPerruquettiPolyakov2014},
the disturbance term because $r_n+\kappa=0$.

For $d>0$, the gauge $\gauge{d}(x):=\sum_{i=1}^{n}|x_i|^{d/r_i}$ is continuous, positive
definite, proper and $\rr$-homogeneous of degree $d$. The remaining proofs use two facts
of~\citep[Lemmas~6 and~7]{SanchezMoreno2019}. For a GF $g$,
the one-sided extension $g_s$ replaces, as for $f$, every factor $\sgnp{x_i}{0}$ of $g$ by $s_i$.
If $\mu$ is a lift for a GF $g$ of degree $d_g$, then $g_s(x)=\assoc{s}{g}(y)$ for $x\in\cOrth{s}$ and
$y_i:=|x_i|^{1/\mu_i}$. If moreover $\mu=k\rr$ with $k>0$, then $\assoc{s}{g}$ is homogeneous of
degree $kd_g$, and $\sum_iy_i^{kd}=\gauge{d}(x)$ for every $d>0$.

\begin{proof}[Proof of Lemma~\ref{lem:lift}]
A diagonal term $|x_i|^{m/r_i}$ lifts to $y_i^{k^\ast m}$, an even power because $k^\ast$ is
even, and a cross term has $\mu^\ast_ia_i\in2\Z$ by definition of the lattice. So every monomial
of $\assoc{s}{V}$ has even exponents and degree $\sum_i\mu^\ast_ia_i=k^\ast m$. A term of $W$ is
the product of a term of $\partial_iV$ and a term of $f_i$ or, for $i=n$, the constant
$-\sigma\delta_0$. Terms of $V$ with $a_i=0$ do not depend on $x_i$ and do not contribute to
$\partial_iV$. For the others, the exponent vector of the product is $a-\mathbf 1_i+\bar a$,
where $a$ belongs to the term of $V$, with $a_i\ge1$ by admissibility, $\mathbf 1_i$ is the $i$th
unit vector, and $\bar a\ge0$ belongs to the term of $f_i$ ($\bar a=0$ for the disturbance). The
lifted exponents are the components of $\mu^\ast\circ a-\mu^\ast_i\mathbf 1_i+\mu^\ast\circ\bar a$,
with $\circ$ the componentwise product. They are nonnegative, since $\mu^\ast_ia_i\ge\mu^\ast_i$,
and even: $\mu^\ast\circ a$ as for $V$, $\mu^\ast_i=k^\ast r_i$ as a multiple of the even
integer $k^\ast$, and $\mu^\ast\circ\bar a$ by the choice of $k^\ast$. The degree is $k^\ast(m-r_i+r_i+\kappa)=k^\ast(m+\kappa)$, since a term of $f_i$
has weighted degree $r_i+\kappa$; for the disturbance term it is $k^\ast(m-r_n)=k^\ast(m+\kappa)$
because $r_n+\kappa=0$. A polynomial with even exponents only satisfies
$\Phi(y)=\Phi(|y_1|,\dots,|y_n|)$, which gives the last statement.
\end{proof}

\begin{proof}[Proof of Lemma~\ref{lem:gram}]
Let $\Sigma(y):=\sum_iy_i^{d}$, $z:=\mvec{d/2}$ and $\hat E:=\Phi-\eps\Sigma-z^{\mathsf T}\hat Qz$.
An entry $(\gamma,\gamma')$ of $\hat Q$ contributes to the monomial $y^{\gamma+\gamma'}$, which
has even exponents, and an entry removed from $Q$ to a monomial with an odd exponent, which
$\Phi-\eps\Sigma$ lacks. So $\hat E$ is the part of $E$ with even exponents, and
$\|\hat E\|_1\le\|E\|_1$. For a monomial
$y^\nu$ of degree $d$, the weighted inequality of arithmetic and geometric means gives
$|y^\nu|=\prod_i(y_i^{d})^{\nu_i/d}\le\sum_i(\nu_i/d)\,y_i^{d}\le\Sigma(y)$, as $d$ is
even, so $|\hat E(y)|\le\|\hat E\|_1\Sigma(y)$ on $\R^n$. As $\hat Q\succeq0$,
$\Phi=\eps\Sigma+z^{\mathsf T}\hat Qz+\hat E\ge(\eps-\|\hat E\|_1)\Sigma\ge(\eps-\|E\|_1)\Sigma$.
\end{proof}

For a $C^1$ function $V$, an orthant $s$, gains $\lambda$ and $\delta\in\R$, write
\begin{equation}\label{eq:ws}
  W_s(x;\lambda,\delta):=-\nabla V(x)\cdot\bigl(f_s(x;\lambda)+\delta\bvin\bigr),
  \qquad x\in\cOrth{s}.
\end{equation}
By~\eqref{eq:inclusion}, $F(x)$ is the convex hull of the points $f_s(x;\lambda)+\sigma\delta_0\bvin$,
$s\in\adjset(x)$, $\sigma\in\{-1,1\}$, since the Minkowski sum of two convex hulls is the convex
hull of the pairwise sums. As $v\mapsto\nabla V(x)\cdot v$ is linear,
\begin{equation}\label{eq:vertex-consequence}
  \max_{v\in F(x)}\nabla V(x)\cdot v\ =\ \max_{s\in\adjset(x),\,\sigma\in\{-1,1\}}
  \bigl(-W_s(x;\lambda,\sigma\delta_0)\bigr).
\end{equation}
The proof of Theorem~\ref{thm:main} rests on two further claims.

\emph{Claim A (closed orthants).} Let $g$ be a GF of degree $m'>0$ with a lift $\mu=k\rr$,
$k>0$. If $\assoc{s}{g}(y)\ge\eps_0\sum_iy_i^{km'}$ on $\R^n_{\ge0}$ for every orthant $s$, with
$\eps_0>0$, then $g_s\ge\eps_0\gauge{m'}$ on $\cOrth{s}$ for every $s$.

\emph{Proof.} For $x\in\cOrth{s}$ and $y_i:=|x_i|^{1/\mu_i}$, the two facts above give
$g_s(x)=\assoc{s}{g}(y)\ge\eps_0\sum_iy_i^{km'}=\eps_0\gauge{m'}(x)$. \qed

\emph{Claim B (gains and disturbance).} Let $V$ be $C^1$ and $x\in\cOrth{s}$. If
$W_s(x;\vtx,\sigma\delta_0)\ge\eps_0$ for every vertex $\vtx$ of $\gainbox$ and
$\sigma\in\{-1,1\}$, then $W_s(x;\lambda,\delta)\ge\eps_0$ for all $\lambda\in\gainbox$ and
$|\delta|\le\delta_0$.

\emph{Proof.} One-sided extension acts term by term, so
$W_s(x;\lambda,\delta)=-\nabla V(x)\cdot g_{0,s}(x)-\sum_j\lambda_j\nabla V(x)\cdot
g_{j,s}(x)-\delta\,\partial_nV(x)$ is affine in $(\lambda,\delta)$, and an affine function on
the polytope $\gainbox\times[-\delta_0,\delta_0]$ attains its minimum at a vertex. \qed

For an accepted certificate, let $\eps_V$ and $\eps_W$ be $\eps$ minus the largest residual
$\|E\|_1$ over the witnesses for $V$ and for the $W^{\vtx,\sigma}$; both are positive.

\begin{proof}[Proof of Theorem~\ref{thm:main}]
\emph{Step 1: conclusion (i).} By acceptance and Lemma~\ref{lem:gram},
$\assoc{s}{V}(y)\ge\eps_V\sum_iy_i^{k^\ast m}$ on $\R^n$ for every $s$. As the signed exponents of
$V$ are at least one, $V$ has no factor $\sgnp{x_i}{0}$ and $V_s=V$ on $\cOrth{s}$. Claim~A gives
$V\ge\eps_V\gauge{m}$ on every closed orthant, hence on $\R^n$, so $V$ is positive definite and
proper; it is $C^1$ because its terms are admissible. Now let $\vtx$ be a vertex of $\gainbox$,
$\sigma\in\{-1,1\}$ and $s$ an orthant. As $m+\kappa=m-r_n>0$, acceptance, Lemma~\ref{lem:gram}
and Claim~A give $(W^{\vtx,\sigma})_s\ge\eps_W\gauge{m+\kappa}$ on $\cOrth{s}$. The continuous
functions $(W^{\vtx,\sigma})_s$ and $W_s(\cdot;\vtx,\sigma\delta_0)$ agree on $\Orth{s}$, hence on
$\cOrth{s}$. For real $\lambda\in\gainbox$, Claim~B extends the bound to $\lambda$ and every
$|\delta|\le\delta_0$, and~\eqref{eq:vertex-consequence} gives
$\max_{v\in F(x)}\nabla V(x)\cdot v\le-\eps_W\gauge{m+\kappa}(x)<0$ for $x\ne0$.

\emph{Step 2: decrease and asymptotic stability.} This step uses only (i), the homogeneity of
$V$ of degree $m$ and the properties of $F$ stated after Lemma~\ref{lem:vertex}. The function
$h(x):=\max_{v\in F(x)}\nabla V(x)\cdot v$ is upper semicontinuous: if $x_k\to x$ and
$v_k\in F(x_k)$ attain the maxima, the $v_k$ are bounded and their limit points lie in $F(x)$,
because $F$ is upper semicontinuous with compact values, and $\nabla V$ is continuous. As
$\partial_iV$ is homogeneous of degree $m-r_i$ and
$F(\Dil{\theta}x)=\theta^{\kappa}\Dil{\theta}F(x)$, $h(\Dil{\theta}x)=\theta^{m+\kappa}h(x)$. On
the compact set $\{V=1\}$, which avoids the origin, $h$ attains a maximum $-c_0<0$, and every
$x\ne0$ is $\Dil{\theta}\hat x$ with $\theta:=V(x)^{1/m}$ and $V(\hat x)=1$, so
$h(x)\le-c_0V(x)^{(m+\kappa)/m}$. Along a solution, $V\circ x$ is absolutely continuous on compact
intervals, and the chain rule gives
$\frac{d}{dt}V(x(t))\le h(x(t))\le-c_0V(x(t))^{(m+\kappa)/m}$ almost everywhere. Solutions exist
locally~\citep[Theorem~3.6]{BernuauEfimovPerruquettiPolyakov2014}; each stays in the compact set
$\{V\le V(x(0))\}$, on which $F$ is bounded, and so extends to $[0,\infty)$. Strong stability
follows because $V$ is positive definite, proper and nonincreasing along solutions, and
comparison with $\dot v\le-c_0v^{(m+\kappa)/m}$ gives uniform
attraction~\citep{BhatBernstein2005},~\citep[Corollary~4.25]{BernuauEfimovPerruquettiPolyakov2014}.

\emph{Step 3: finite time.} As $\kappa=-r_n<0$, $(m+\kappa)/m<1$. By Step~2,
$v:=V(x(\cdot))$ satisfies $\dot v\le-c_0v^{(m+\kappa)/m}$ almost everywhere, so $v^{-\kappa/m}$
decreases at least at the rate $-\kappa c_0/m$ while $v>0$. Hence $v$ vanishes no later than
$T(x(0)):=mV(x(0))^{-\kappa/m}/(-\kappa c_0)$ and, being nonnegative and nonincreasing, stays
zero. The bound $T$ holds for every solution from $x(0)$, so the settling-time function, the
supremum over these solutions of the time at which they reach the origin, is at most $T$; it is
therefore locally bounded and continuous at the origin, which together with Step~2 gives
finite-time stability~\citep[Definition~5.2 and Corollary~4.25]{BernuauEfimovPerruquettiPolyakov2014}.
Finally, for an accepted certificate, Step~1 gives $h\le-\eps_W\gauge{m+\kappa}$ for every
$\lambda\in\gainbox$, so $c_0$ can be taken as $\eps_W\min_{V=1}\gauge{m+\kappa}$; then neither
$c_0$ nor $T$ depends on $\lambda$, which completes conclusion~(ii).
\end{proof}

\begin{proof}[Proof of Proposition~\ref{prop:scaling}]
For a term $t$ with exponent vector $a$, $t(qx)=q^{|a|}t(x)$, so
$\tilde f_i(\tilde x)=q\sum_tc_tt(\tilde x/q)=\sum_tc_tq^{1-|a_t|}t(\tilde x)$; the properties of
$F$ stated after Lemma~\ref{lem:vertex} do not use rationality and hold for $f$ and $\tilde f$.
Scaling preserves signs, so $\adjset(qx)=\adjset(x)$ and $\tilde f_s(qx)=qf_s(x)$ for every $s$;
hence $\tilde F(qx)=qF(x)$ by~\eqref{eq:inclusion}, which gives the correspondence of solutions.
Let $V$ be a strict Lyapunov function for $\tilde F$ and put $\bar V(x):=V(qx)$. Then $\bar V$ is
$C^1$, positive definite and proper, and, with $\nabla\bar V(x)=q\nabla V(qx)$,
$\max_{v\in F(x)}\nabla\bar V(x)\cdot v=\max_{\tilde v\in \tilde F(qx)}\nabla V(qx)\cdot\tilde v<0$ for
$x\ne0$, so $\bar V$ is a strict Lyapunov function for $F$. If $V$ is a GF of degree $m$, then
$\bar V=\sum_j\alpha_jq^{|a^{(j)}|}t_j$ is one with the same terms, and Steps~2 and~3 of the
proof of Theorem~\ref{thm:main} give (ii).
\end{proof}

\begin{proof}[Proof of Proposition~\ref{prop:even}]
Put $U(x):=V(-x)$, so that $V_{\mathrm e}=\frac12(V+U)$. On an orthant $s$, let
$x=(s_1y_1^{\mu^\ast_1},\dots,s_ny_n^{\mu^\ast_n})$ with $y\in\R^n_{>0}$. Then $-x\in\Orth{-s}$
with the same $y$, so $\assoc{s}{U}=\assoc{-s}{V}$. With $\nabla U(x)=-\nabla V(-x)$ and
$f_s(x;\vtx)=-f_{-s}(-x;\vtx)$,
$-\nabla U(x)\cdot\bigl(f_s(x;\vtx)+\sigma\delta_0\bvin\bigr)
=-\nabla V(-x)\cdot\bigl(f_{-s}(-x;\vtx)-\sigma\delta_0\bvin\bigr)$, so the decrease rate
$W_U^{\vtx,\sigma}$ of $U$ satisfies $\assoc{s}{W_U^{\vtx,\sigma}}=\assoc{-s}{W^{\vtx,-\sigma}}$.
Hence $\assoc{s}{V_{\mathrm e}}=\frac12(\assoc{s}{V}+\assoc{-s}{V})$, and the decrease rate of
$V_{\mathrm e}$ has the associated form
$\frac12\bigl(\assoc{s}{W^{\vtx,\sigma}}+\assoc{-s}{W^{\vtx,-\sigma}}\bigr)$. The two witnesses of
each pair are indexed by the same monomials; let $Q$ be their average. The residual of $Q$ is the
average of the two residuals, so its norm is below $\eps$; the entries set to zero in $\hat Q$
depend only on the monomials, so $\hat Q$ is the average of two positive semidefinite matrices. The terms of $V_{\mathrm e}$ are terms of $V$, so
$V_{\mathrm e}\in\operatorname{span}\Lib_m$ has rational coefficients.
\end{proof}

\begin{proof}[Proof of~\eqref{eq:levant-conversion}]
The recursive differentiator of order $n-1$
reads, as in~\citep[eq.~(5)]{LevantLivneYu2017} with the misprinted exponent of its second line corrected, %
$\dot z_0=v_0:=-\hat\lambda_{n-1}L^{1/n}\sgnp{z_0-f_0}{(n-1)/n}+z_1$,
$\dot z_j=v_j:=-\hat\lambda_{n-1-j}L^{1/(n-j)}\sgnp{z_j-v_{j-1}}{(n-1-j)/(n-j)}+z_{j+1}$ for
$1\le j\le n-2$, and $\dot z_{n-1}=-\hat\lambda_0L\sgnp{z_{n-1}-v_{n-2}}{0}$. By induction,
$z_j-v_{j-1}=\lambda_jL^{j/n}\sgnp{z_0-f_0}{(n-j)/n}$ for $j=1,\dots,n-1$: for $j=1$ this is the
definition of $v_0$, and if it holds for $j\le n-2$, then, since
$\sgnp{\sgnp{u}{a}}{b}=\sgnp{u}{ab}$,
$z_{j+1}-v_j=\hat\lambda_{n-1-j}L^{1/(n-j)}(\lambda_jL^{j/n})^{(n-1-j)/(n-j)}\sgnp{z_0-f_0}{(n-1-j)/n}$,
where the power of $L$ is $(j+1)/n$ because $n+j(n-1-j)=(n-j)(j+1)$, and the coefficient is
$\lambda_{j+1}$ by~\eqref{eq:levant-conversion}. Hence the two forms have the same right-hand
side, with $\lambda_n=\hat\lambda_0$, and the same Filippov solutions.
\end{proof}

\begin{proof}[Proof of Lemma~\ref{lem:levant-inclusion}]
As $f_0^{(n-1)}$ is Lipschitz with constant $L$, it is absolutely continuous, and $f_0^{(n)}$ exists
almost everywhere, is measurable and satisfies $|f_0^{(n)}|\le L$. All components
of~\eqref{eq:levant-diff} except the last are continuous in $z$, and the last is the relay
$-\lambda_nL\sgnp{z_0-f_0(t)}{0}$, so the Filippov set at $(t,z)$ is the product of the continuous
components with $-\lambda_nL\Sign(z_0-f_0(t))$ \citep{PadenSastry1987}. The function $e=z-\bar f_0$ is
absolutely continuous, and almost everywhere
$\dot e_i=-\lambda_iL^{i/n}\sgnp{e_1}{(n-i)/n}+e_{i+1}$ for $i<n$ and
$\dot e_n\in-\lambda_nL\Sign(e_1)-f_0^{(n)}(t)\subseteq-\lambda_nL\Sign(e_1)+[-L,L]$, or
$\subseteq-\lambda_nL\Sign(e_1)$ if $f_0^{(n)}=0$ almost everywhere.
\end{proof}

\begin{proof}[Proof of Proposition~\ref{prop:czm}]
The family of~\citep[eqs.~(1)--(4)]{CruzZavalaMoreno2019} uses the scaled errors
$\tilde e_i:=e_i/\lambda_{i-1}$, $\lambda_0:=1$, in which~\eqref{eq:levant} reads
$\dot{\tilde e}_i=-\tilde k_i(\sgnp{\tilde e_1}{(n-i)/n}-\tilde e_{i+1})$ for $i<n$ and
$\dot{\tilde e}_n\in-\tilde k_n(\Sign(\tilde e_1)+\frac{\delta_0}{\lambda_n}[-1,1])$, with
$\tilde k_i:=\lambda_i/\lambda_{i-1}$. A member is
$V(\tilde e)=\sum_{j=1}^{n-1}\beta_jZ_j(\tilde e_j,\tilde e_{j+1})+\beta_n|\tilde e_n|^{\bar p}/\bar p$ with
$Z_j=\tfrac{r_j}{\bar p}|\tilde e_j|^{\bar p/r_j}-\tilde e_j\sgnp{\tilde e_{j+1}}{(\bar p-r_j)/r_{j+1}}
+\tfrac{\bar p-r_j}{\bar p}|\tilde e_{j+1}|^{\bar p/r_{j+1}}$, $r_j=n+1-j$. At
the point $\bar e:=(0,\dots,0,\zeta)$ of the scaled errors, $\zeta\ne0$, only $Z_{n-1}$ and the last term contribute to the
gradient: $\partial_{n-1}V(\bar e)=-\beta_{n-1}\sgnp{\zeta}{\bar p-2}$ and
$\partial_nV(\bar e)=(\beta_{n-1}(\bar p-2)+\beta_n)\sgnp{\zeta}{\bar p-1}$. There
$\dot{\tilde e}_{n-1}=\tilde k_{n-1}\zeta$ and $\dot{\tilde e}_n$ ranges over
$\tilde k_n(1+\delta_0/\lambda_n)[-1,1]$, so
\[
  \max_v\nabla V(\bar e)\cdot v=|\zeta|^{\bar p-1}\Bigl(-\beta_{n-1}\tilde k_{n-1}
  +\bigl(\beta_{n-1}(\bar p-2)+\beta_n\bigr)\tilde k_n\Bigl(1+\frac{\delta_0}{\lambda_n}\Bigr)\Bigr).
\]
A strict Lyapunov function needs this to be negative, and $\tilde k_{n-1}/\tilde k_n=\vartheta$
gives the first inequality of~\eqref{eq:czm-necessary}; the second follows from
$\bar p\ge2n-1$ and $\beta_n>0$. The conclusion does not depend on the value assigned to the
relay at $e_1=0$: on the open set next to $(0,\dots,0,\zeta)$ where $e_1$ has the sign opposite
to $\zeta$, the relay is single-valued, and under the constant disturbance
$\delta_0\sign(\zeta)$ the derivative of the member along solutions tends to the value computed
above, so it is positive there whenever $\vartheta$ lies below the first bound
in~\eqref{eq:czm-necessary}.
\end{proof}

\begin{proof}[Proof of Proposition~\ref{prop:twisting}]
Let $\delta_1:=2047/4096$, and let $\eps_W$ be the decrease margin of the certificate at
$\delta_1$. With the gains fixed, $W_s(x;\delta)$ of~\eqref{eq:ws} is affine in $\delta$. On the
axis $x_2=0$, $\partial_2V=\tfrac{15}{32}\sgnp{x_1}{2}$ and the field is
$(0,-2s_1-\tfrac32s_2+\delta)$, so
$W_s(x_1,0;\delta)=\tfrac{15}{32}|x_1|^2(2+\tfrac32s_1s_2-s_1\delta)\ge
\tfrac{15}{32}(\tfrac12-|\delta|)|x_1|^2$. Off the axis, $W_s$ is homogeneous of degree~$4$, so it
suffices to take $x=(s_1u^2,s_2)$ with $u\ge0$. As $V$ is even and $f_{-s}(-x)=-f_s(x)$, the
cases $(s,\delta)$ and $(-s,-\delta)$ coincide, and at $\delta=\pm1/2$ the remaining four cases
$(s_1,s_2,\delta)=(1,1,\tfrac12)$, $(1,1,-\tfrac12)$, $(1,-1,\tfrac12)$, $(1,-1,-\tfrac12)$ give the
polynomials
\begin{align*}
  &\tfrac{45}{32}u^4+5u^3-\tfrac{69}{16}u^2-\tfrac{15}{8}u+\tfrac{183}{128}, &&
  \tfrac{15}{8}u^4+\tfrac{15}{2}u^3-\tfrac{87}{16}u^2-\tfrac{15}{8}u+\tfrac{57}{32}, \\
  &\tfrac52u^3-\tfrac{15}{16}u^2+\tfrac{15}{8}u+\tfrac38, &&
  \tfrac{15}{32}u^4-\tfrac{33}{16}u^2+\tfrac{15}{8}u+\tfrac{3}{128}.
\end{align*}
Each is positive at $u=0$, has a positive leading coefficient, and has no root in $[0,\infty)$
by its Sturm sequence over~$\Q$. So $W_s(\cdot;\pm\tfrac12)\ge0$ on every closed orthant. By the
certificate and Claim~B, $W_s(x;\delta)\ge\eps_W\gauge{4}(x)$ for $|\delta|\le\delta_1$. For
$\delta_1<|\delta|\le\delta_0<\tfrac12$, affinity gives
$W_s(x;\delta)=\tau W_s(x;\delta_1\sign\delta)+(1-\tau)W_s(x;\tfrac12\sign\delta)$ with
$\tau=(\tfrac12-|\delta|)/(\tfrac12-\delta_1)\in(0,1)$, so $W_s(x;\delta)\ge\tau\eps_W\gauge{4}(x)$.
Hence $W_s(x;\delta)>0$ for $x\in\cOrth{s}\setminus\{0\}$, every $s$ and every
$|\delta|\le\delta_0$. Now~\eqref{eq:vertex-consequence} shows that~\eqref{eq:twisting-V}, which
is positive definite and proper by Step~1 of the proof of Theorem~\ref{thm:main}, is a strict
Lyapunov function, and Steps~2 and~3 of that proof give the rest.
\end{proof}

\section{Certified Lyapunov functions}\label{app:listings}

Each function is $V(x)=\sum_j\alpha_jt_j(x)$ with the exact coefficients $\alpha_j$ and the
terms $t_j$ of Tables~\ref{tab:list-levant2} to~\ref{tab:list-pid}, diagonal terms first, read column by column. Every denominator is a power of
two, and each function is the shortest rounding of its design that the exact check accepted %
(Section~\ref{sec:construction:loop}). The functions with $52$, $83$, $96$ and $507$ terms, and all
certificates with their margins and Gram matrices, are in the repository named under Data
availability.

\begin{table}[!htb]
\centering\footnotesize
\caption{Levant's differentiator of order two: degree $m=8$, weights $\rr=(3,2,1)$, $29$ terms,
in the error coordinates $e$ of~\eqref{eq:levant}; certified at $\delta_0=1$ for tuning a with
$\lambda_2\in[2.121,2.122]$ and for tuning b with $\lambda_2\in[2.598,2.599]$.}\label{tab:list-levant2}
\begin{tabular}{@{}r@{$/$}l@{\;}l@{\qquad}r@{$/$}l@{\;}l@{\qquad}r@{$/$}l@{\;}l@{}}\toprule
\multicolumn{2}{@{}c@{\;}}{$\alpha_j$} & $t_j$ & \multicolumn{2}{c@{\;}}{$\alpha_j$} & $t_j$ & \multicolumn{2}{c@{\;}}{$\alpha_j$} & $t_j$ \\
\midrule
\multicolumn{1}{@{}r@{}}{$1$} & & $|e_1|^{8/3}$ & $-53$ & $2^{5}$ & $\sgnp{e_1}{5/3}\,\sgnp{e_3}{3}$ & $263$ & $2^{10}$ & $|e_2|^{3/2}\,|e_3|^{5}$ \\
$491$ & $2^{10}$ & $|e_2|^{4}$ & $421$ & $2^{10}$ & $|e_1|^{4/3}\,|e_3|^{4}$ & $19$ & $2^{5}$ & $\sgnp{e_2}{3/2}\,\sgnp{e_3}{5}$ \\
$113$ & $2^{15}$ & $|e_3|^{8}$ & $353$ & $2^{9}$ & $\sgnp{e_1}{4/3}\,\sgnp{e_3}{4}$ & $-335$ & $2^{11}$ & $e_2\,\sgnp{e_3}{6}$ \\
$-337$ & $2^{8}$ & $\sgnp{e_1}{2}\,e_2$ & $-265$ & $2^{11}$ & $e_1\,\sgnp{e_3}{5}$ & $-451$ & $2^{10}$ & $\sgnp{e_1}{4/3}\,|e_2|^{3/2}\,e_3$ \\
$497$ & $2^{9}$ & $|e_1|^{5/3}\,|e_2|^{3/2}$ & $-249$ & $2^{9}$ & $\sgnp{e_2}{7/2}\,e_3$ & $-5$ & $2^{2}$ & $|e_1|^{4/3}\,e_2\,\sgnp{e_3}{2}$ \\
$9$ & $2^{3}$ & $|e_1|^{4/3}\,|e_2|^{2}$ & $-337$ & $2^{9}$ & $\sgnp{e_2}{3}\,\sgnp{e_3}{2}$ & $257$ & $2^{8}$ & $\sgnp{e_1}{4/3}\,e_2\,|e_3|^{2}$ \\
$-59$ & $2^{5}$ & $e_1\,\sgnp{e_2}{5/2}$ & $131$ & $2^{7}$ & $|e_2|^{5/2}\,|e_3|^{3}$ & $173$ & $2^{8}$ & $e_1\,|e_2|^{2}\,e_3$ \\
$-381$ & $2^{14}$ & $\sgnp{e_1}{7/3}\,e_3$ & $29$ & $2^{5}$ & $\sgnp{e_2}{5/2}\,\sgnp{e_3}{3}$ & $151$ & $2^{7}$ & $e_1\,|e_2|^{3/2}\,\sgnp{e_3}{2}$ \\
$-93$ & $2^{9}$ & $|e_1|^{2}\,|e_3|^{2}$ & $-417$ & $2^{10}$ & $|e_2|^{2}\,|e_3|^{4}$ & $-467$ & $2^{9}$ & $e_1\,e_2\,|e_3|^{3}$ \\
$9$ & $2^{3}$ & $\sgnp{e_1}{2}\,\sgnp{e_3}{2}$ & $-369$ & $2^{8}$ & $\sgnp{e_2}{2}\,\sgnp{e_3}{4}$ & \multicolumn{2}{l@{\;}}{} &  \\
\bottomrule\end{tabular}
\end{table}

\begin{table}[!htb]
\centering\footnotesize
\caption{Continuous twisting: degree $m=5$, weights $\rr=(3,2,1)$, $9$ terms, for~\eqref{eq:cta}
at G1 $=(25,15,2.3,1.1)$ and $\delta_0=1$.}\label{tab:list-cta}
\begin{tabular}{@{}r@{$/$}l@{\;}l@{\qquad}r@{$/$}l@{\;}l@{\qquad}r@{$/$}l@{\;}l@{}}\toprule
\multicolumn{2}{@{}c@{\;}}{$\alpha_j$} & $t_j$ & \multicolumn{2}{c@{\;}}{$\alpha_j$} & $t_j$ & \multicolumn{2}{c@{\;}}{$\alpha_j$} & $t_j$ \\
\midrule
\multicolumn{1}{@{}r@{}}{$1$} & & $|x_1|^{5/3}$ & $23$ & $2^{6}$ & $x_1\,x_2$ & $29$ & $2^{17}$ & $|x_2|^{3/2}\,|x_3|^{2}$ \\
$1$ & $2^{5}$ & $|x_2|^{5/2}$ & $7$ & $2^{10}$ & $\sgnp{x_1}{4/3}\,x_3$ & $-25$ & $2^{16}$ & $\sgnp{x_2}{3/2}\,\sgnp{x_3}{2}$ \\
$3$ & $2^{21}$ & $|x_3|^{5}$ & $-21$ & $2^{12}$ & $x_1\,\sgnp{x_3}{2}$ & $-17$ & $2^{19}$ & $x_2\,\sgnp{x_3}{3}$ \\
\bottomrule\end{tabular}

\smallskip
\parbox{0.8\textwidth}{\footnotesize The small coefficients reflect the scales of the states: in
the coordinates $(x_1,x_2/4,x_3/16)$, all nine coefficients lie between $7/64$ and $3/2$ in absolute value.}%
\end{table}

\begin{table}[!htb]
\centering\footnotesize
\caption{PID-like controller: degree $m=7$, weights $\rr=(3,2,1)$, $21$ terms, for~\eqref{eq:cta}
with $k_4=0$ at D1 $=(2.7,5.345,1.1)$ and $\Delta=\delta_0=1$.}\label{tab:list-pid}
\begin{tabular}{@{}r@{$/$}l@{\;}l@{\qquad}r@{$/$}l@{\;}l@{\qquad}r@{$/$}l@{\;}l@{}}\toprule
\multicolumn{2}{@{}c@{\;}}{$\alpha_j$} & $t_j$ & \multicolumn{2}{c@{\;}}{$\alpha_j$} & $t_j$ & \multicolumn{2}{c@{\;}}{$\alpha_j$} & $t_j$ \\
\midrule
\multicolumn{1}{@{}r@{}}{$1$} & & $|x_1|^{7/3}$ & $14299$ & $2^{18}$ & $|x_1|^{5/3}\,|x_3|^{2}$ & $13911$ & $2^{13}$ & $|x_2|^{2}\,|x_3|^{3}$ \\
$9489$ & $2^{12}$ & $|x_2|^{7/2}$ & $-9387$ & $2^{15}$ & $\sgnp{x_1}{5/3}\,\sgnp{x_3}{2}$ & $-13169$ & $2^{12}$ & $\sgnp{x_2}{2}\,\sgnp{x_3}{3}$ \\
$5479$ & $2^{25}$ & $|x_3|^{7}$ & $1817$ & $2^{15}$ & $|x_1|^{4/3}\,|x_3|^{3}$ & $2501$ & $2^{13}$ & $|x_2|^{3/2}\,|x_3|^{4}$ \\
$7475$ & $2^{13}$ & $\sgnp{x_1}{5/3}\,x_2$ & $3257$ & $2^{15}$ & $\sgnp{x_1}{4/3}\,\sgnp{x_3}{3}$ & $-57$ & $2^{11}$ & $x_2\,\sgnp{x_3}{5}$ \\
$8141$ & $2^{12}$ & $|x_1|^{4/3}\,|x_2|^{3/2}$ & $-8357$ & $2^{18}$ & $x_1\,\sgnp{x_3}{4}$ & $9083$ & $2^{14}$ & $|x_1|^{4/3}\,x_2\,x_3$ \\
$3107$ & $2^{11}$ & $\sgnp{x_1}{4/3}\,\sgnp{x_2}{3/2}$ & $-9445$ & $2^{11}$ & $\sgnp{x_2}{3}\,x_3$ & $5283$ & $2^{13}$ & $x_1\,|x_2|^{3/2}\,x_3$ \\
$-14669$ & $2^{19}$ & $\sgnp{x_1}{2}\,x_3$ & $15845$ & $2^{12}$ & $\sgnp{x_2}{5/2}\,\sgnp{x_3}{2}$ & $2047$ & $2^{13}$ & $x_1\,x_2\,|x_3|^{2}$ \\
\bottomrule\end{tabular}
\end{table}


\begin{thebibliography}{10}
\expandafter\ifx\csname url\endcsname\relax
  \def\url#1{\texttt{#1}}\fi
\expandafter\ifx\csname urlprefix\endcsname\relax\def\urlprefix{URL }\fi
\expandafter\ifx\csname href\endcsname\relax
  \def\href#1#2{#2} \def\path#1{#1}\fi

\bibitem{Levant2005}
A.~Levant, Homogeneity approach to high-order sliding mode design, Automatica
  41~(5) (2005) 823--830.
\newblock \href {https://doi.org/10.1016/j.automatica.2004.11.029}
  {\path{doi:10.1016/j.automatica.2004.11.029}}.

\bibitem{SanchezMoreno2019}
T.~S{\'a}nchez, J.~A. Moreno, Design of {L}yapunov functions for a class of
  homogeneous systems: Generalized forms approach, Int. J. Robust Nonlinear
  Control 29~(3) (2019) 661--681.
\newblock \href {https://doi.org/10.1002/rnc.4274}
  {\path{doi:10.1002/rnc.4274}}.

\bibitem{MorenoOsorio2012}
J.~A. Moreno, M.~Osorio, Strict {L}yapunov functions for the super-twisting
  algorithm, IEEE Trans. Autom. Control 57~(4) (2012) 1035--1040.
\newblock \href {https://doi.org/10.1109/TAC.2012.2186179}
  {\path{doi:10.1109/TAC.2012.2186179}}.

\bibitem{PolyakovPoznyak2009TAC}
A.~Polyakov, A.~Poznyak, Reaching time estimation for ``super-twisting'' second
  order sliding mode controller via {L}yapunov function designing, IEEE Trans.
  Autom. Control 54~(8) (2009) 1951--1955.
\newblock \href {https://doi.org/10.1109/TAC.2009.2023781}
  {\path{doi:10.1109/TAC.2009.2023781}}.

\bibitem{SeeberHorn2017}
R.~Seeber, M.~Horn, Stability proof for a well-established super-twisting
  parameter setting, Automatica 84 (2017) 241--243.
\newblock \href {https://doi.org/10.1016/j.automatica.2017.07.002}
  {\path{doi:10.1016/j.automatica.2017.07.002}}.

\bibitem{PolyakovPoznyak2009Automatica}
A.~Polyakov, A.~Poznyak, Lyapunov function design for finite-time convergence
  analysis: ``twisting'' controller for second-order sliding mode realization,
  Automatica 45~(2) (2009) 444--448.
\newblock \href {https://doi.org/10.1016/j.automatica.2008.07.013}
  {\path{doi:10.1016/j.automatica.2008.07.013}}.

\bibitem{SantiestebanFridmanMoreno2010}
R.~Santiesteban, L.~Fridman, J.~A. Moreno, Finite-time convergence analysis for
  ``{T}wisting'' controller via a strict {L}yapunov function, in: 11th
  International Workshop on Variable Structure Systems (VSS), 2010, pp. 1--6.
\newblock \href {https://doi.org/10.1109/VSS.2010.5545144}
  {\path{doi:10.1109/VSS.2010.5545144}}.

\bibitem{PolyakovPoznyak2012IMA}
A.~Polyakov, A.~Poznyak, Unified {L}yapunov function for a finite-time
  stability analysis of relay second-order sliding mode control systems, IMA J.
  Math. Control Inf. 29~(4) (2012) 529--550.
\newblock \href {https://doi.org/10.1093/imamci/dns007}
  {\path{doi:10.1093/imamci/dns007}}.

\bibitem{SanchezMoreno2014VSS}
T.~S{\'a}nchez, J.~A. Moreno, Lyapunov functions for {T}wisting and {T}erminal
  controllers, in: 13th International Workshop on Variable Structure Systems
  (VSS), 2014, pp. 1--6.
\newblock \href {https://doi.org/10.1109/VSS.2014.6881136}
  {\path{doi:10.1109/VSS.2014.6881136}}.

\bibitem{TorresGonzalezSanchezFridmanMoreno2017}
V.~Torres-Gonz{\'a}lez, T.~S{\'a}nchez, L.~M. Fridman, J.~A. Moreno, Design of
  continuous twisting algorithm, Automatica 80 (2017) 119--126.
\newblock \href {https://doi.org/10.1016/j.automatica.2017.02.035}
  {\path{doi:10.1016/j.automatica.2017.02.035}}.

\bibitem{PerezVenturaMendozaAvilaFridman2021}
U.~P{\'e}rez-Ventura, J.~Mendoza-{\'A}vila, L.~Fridman, Design of a
  proportional integral derivative-like continuous sliding mode controller,
  Int. J. Robust Nonlinear Control 31~(9) (2021) 3439--3454.
\newblock \href {https://doi.org/10.1002/rnc.5412}
  {\path{doi:10.1002/rnc.5412}}.

\bibitem{Moreno2016VSS}
J.~A. Moreno, Discontinuous integral control for mechanical systems, in: 14th
  International Workshop on Variable Structure Systems (VSS), 2016, pp.
  142--147.
\newblock \href {https://doi.org/10.1109/VSS.2016.7506906}
  {\path{doi:10.1109/VSS.2016.7506906}}.

\bibitem{CruzZavalaMoreno2016}
E.~Cruz-Zavala, J.~A. Moreno, Lyapunov functions for continuous and
  discontinuous differentiators, IFAC-PapersOnLine 49~(18) (2016) 660--665.
\newblock \href {https://doi.org/10.1016/j.ifacol.2016.10.241}
  {\path{doi:10.1016/j.ifacol.2016.10.241}}.

\bibitem{CruzZavalaMoreno2019}
E.~Cruz-Zavala, J.~A. Moreno, Levant's arbitrary-order exact differentiator: A
  {L}yapunov approach, IEEE Trans. Autom. Control 64~(7) (2019) 3034--3039.
\newblock \href {https://doi.org/10.1109/TAC.2018.2874721}
  {\path{doi:10.1109/TAC.2018.2874721}}.

\bibitem{Moreno2012CDC}
J.~A. Moreno, Lyapunov function for {L}evant's second order differentiator, in:
  51st IEEE Conference on Decision and Control, 2012, pp. 6448--6453.
\newblock \href {https://doi.org/10.1109/CDC.2012.6426877}
  {\path{doi:10.1109/CDC.2012.6426877}}.

\bibitem{OrtizRicardezSanchezMoreno2015}
F.~A. Ortiz-Ricardez, T.~S{\'a}nchez, J.~A. Moreno, Smooth {L}yapunov function
  and gain design for a second order differentiator, in: 54th IEEE Conference
  on Decision and Control, 2015, pp. 5402--5407.
\newblock \href {https://doi.org/10.1109/CDC.2015.7403065}
  {\path{doi:10.1109/CDC.2015.7403065}}.

\bibitem{SanchezMorenoOrtizRicardez2016}
T.~S{\'a}nchez, J.~A. Moreno, F.~A. Ortiz-Ricardez, Construction of a smooth
  {L}yapunov function for the robust and exact second-order differentiator,
  Math. Probl. Eng. 2016 (2016) 3740834.
\newblock \href {https://doi.org/10.1155/2016/3740834}
  {\path{doi:10.1155/2016/3740834}}.

\bibitem{SanchezCruzZavalaMoreno2018}
T.~S{\'a}nchez, E.~Cruz-Zavala, J.~A. Moreno, An {SOS} method for the design of
  continuous and discontinuous differentiators, Int. J. Control 91~(11) (2018)
  2597--2614.
\newblock \href {https://doi.org/10.1080/00207179.2017.1393564}
  {\path{doi:10.1080/00207179.2017.1393564}}.

\bibitem{PerezVentura2023}
U.~P{\'e}rez-Ventura, J.~Escobar, L.~Fridman, R.~Iriarte, Design of the
  second-order robust exact differentiator: A describing function approach,
  Int. J. Robust Nonlinear Control 33~(15) (2023) 8890--8910.
\newblock \href {https://doi.org/10.1002/rnc.6922}
  {\path{doi:10.1002/rnc.6922}}.

\bibitem{Levant2003}
A.~Levant, Higher-order sliding modes, differentiation and output-feedback
  control, Int. J. Control 76~(9--10) (2003) 924--941.
\newblock \href {https://doi.org/10.1080/0020717031000099029}
  {\path{doi:10.1080/0020717031000099029}}.

\bibitem{LevantInstructions}
A.~Levant, Robust exact differentiation: {N}umeric differentiation
  instructions, Tel Aviv University.
  \url{https://www.tau.ac.il/~levant/mathappl/dfr_inst.pdf}, accessed 10 July
  2026.

\bibitem{KisoleGargPeet2025}
S.~Kisole, K.~Garg, M.~Peet, Bounding the settling time of finite-time stable
  systems using sum of squares, IFAC-PapersOnLine 59~(19) (2025) 67--72.
\newblock \href {http://arxiv.org/abs/2501.11255} {\path{arXiv:2501.11255}},
  \href {https://doi.org/10.1016/j.ifacol.2025.11.012}
  {\path{doi:10.1016/j.ifacol.2025.11.012}}.

\bibitem{BaierGruneHafstein2012}
R.~Baier, L.~Gr{\"u}ne, S.~F. Hafstein, Linear programming based {L}yapunov
  function computation for differential inclusions, Discrete and Continuous
  Dynamical Systems, Series B 17~(1) (2012) 33--56.
\newblock \href {https://doi.org/10.3934/dcdsb.2012.17.33}
  {\path{doi:10.3934/dcdsb.2012.17.33}}.

\bibitem{NakamuraYamashitaNishitani2002}
H.~Nakamura, Y.~Yamashita, H.~Nishitani, Smooth {L}yapunov functions for
  homogeneous differential inclusions, in: Proceedings of the 41st SICE Annual
  Conference, 2002, pp. 1974--1979.
\newblock \href {https://doi.org/10.1109/SICE.2002.1196633}
  {\path{doi:10.1109/SICE.2002.1196633}}.

\bibitem{BernuauEfimovPerruquettiPolyakov2014}
E.~Bernuau, D.~Efimov, W.~Perruquetti, A.~Polyakov, On homogeneity and its
  application in sliding mode control, J. Franklin Inst. 351~(4) (2014)
  1866--1901.
\newblock \href {https://doi.org/10.1016/j.jfranklin.2014.01.007}
  {\path{doi:10.1016/j.jfranklin.2014.01.007}}.

\bibitem{EfimovUshirobiraMorenoPerruquetti2018}
D.~Efimov, R.~Ushirobira, J.~A. Moreno, W.~Perruquetti, Homogeneous {L}yapunov
  functions: {F}rom converse design to numerical implementation, SIAM J.
  Control Optim. 56~(5) (2018) 3454--3477.
\newblock \href {https://doi.org/10.1137/17M113753X}
  {\path{doi:10.1137/17M113753X}}.

\bibitem{MendozaAvilaEfimovUshirobiraMoreno2021}
J.~Mendoza-{\'A}vila, D.~Efimov, R.~Ushirobira, J.~A. Moreno, Numerical design
  of {L}yapunov functions for a class of homogeneous discontinuous systems,
  Int. J. Robust Nonlinear Control 31~(9) (2021) 3708--3729.
\newblock \href {https://doi.org/10.1002/rnc.5478}
  {\path{doi:10.1002/rnc.5478}}.

\bibitem{SeeberReichhartingerHorn2018}
R.~Seeber, M.~Reichhartinger, M.~Horn, A {L}yapunov function for an extended
  super-twisting algorithm, IEEE Trans. Autom. Control 63~(10) (2018)
  3426--3433.
\newblock \href {https://doi.org/10.1109/TAC.2018.2794411}
  {\path{doi:10.1109/TAC.2018.2794411}}.

\bibitem{SanchezMoreno2014CDC}
T.~S{\'a}nchez, J.~A. Moreno, A constructive {L}yapunov function design method
  for a class of homogeneous systems, in: 53rd IEEE Conference on Decision and
  Control, 2014, pp. 5500--5505.
\newblock \href {https://doi.org/10.1109/CDC.2014.7040249}
  {\path{doi:10.1109/CDC.2014.7040249}}.

\bibitem{Harrison2007}
J.~Harrison, Verifying nonlinear real formulas via sums of squares, in: Theorem
  Proving in Higher Order Logics (TPHOLs 2007), Lecture Notes in Computer
  Science 4732, Vol. 4732 of Lecture Notes in Computer Science, Springer, 2007,
  pp. 102--118.
\newblock \href {https://doi.org/10.1007/978-3-540-74591-4_9}
  {\path{doi:10.1007/978-3-540-74591-4_9}}.

\bibitem{Lofberg2009}
J.~L{\"o}fberg, Pre- and post-processing sum-of-squares programs in practice,
  IEEE Trans. Autom. Control 54~(5) (2009) 1007--1011.
\newblock \href {https://doi.org/10.1109/TAC.2009.2017144}
  {\path{doi:10.1109/TAC.2009.2017144}}.

\bibitem{Filippov1988}
A.~F. Filippov, Differential Equations with Discontinuous Righthand Sides,
  Kluwer Academic Publishers, Dordrecht, 1988.

\bibitem{MOSEK}
{MOSEK ApS}, The {MOSEK} optimizer {API} for {Python} manual, version 11.1.11,
  \url{https://docs.mosek.com/11.1/pythonapi/index.html}, 2026 (accessed 1
  December 2026).

\bibitem{CandesWakinBoyd2008}
E.~J. Cand{\`e}s, M.~B. Wakin, S.~P. Boyd, Enhancing sparsity by reweighted
  $\ell_1$ minimization, J. Fourier Anal. Appl. 14~(5--6) (2008) 877--905.
\newblock \href {https://doi.org/10.1007/s00041-008-9045-x}
  {\path{doi:10.1007/s00041-008-9045-x}}.

\bibitem{RouxVoroninSankaranarayanan2018}
P.~Roux, Y.-L. Voronin, S.~Sankaranarayanan, Validating numerical semidefinite
  programming solvers for polynomial invariants, Form. Methods Syst. Des.
  53~(2) (2018) 286--312.
\newblock \href {https://doi.org/10.1007/s10703-017-0302-y}
  {\path{doi:10.1007/s10703-017-0302-y}}.

\bibitem{DevadzeMagronStreif2025}
G.~Devadze, V.~Magron, S.~Streif, Computer-assisted proofs for {L}yapunov
  stability via sums of squares certificates and constructive analysis, J.
  Autom. Reason. 69~(1) (2025) Article 2.
\newblock \href {https://doi.org/10.1007/s10817-024-09717-2}
  {\path{doi:10.1007/s10817-024-09717-2}}.

\bibitem{BhatBernstein2005}
S.~P. Bhat, D.~S. Bernstein, Geometric homogeneity with applications to
  finite-time stability, Math. Control Signals Syst. 17~(2) (2005) 101--127.
\newblock \href {https://doi.org/10.1007/s00498-005-0151-x}
  {\path{doi:10.1007/s00498-005-0151-x}}.

\bibitem{EfimovPolyakovLevantPerruquetti2017}
D.~Efimov, A.~Polyakov, A.~Levant, W.~Perruquetti, Realization and
  discretization of asymptotically stable homogeneous systems, IEEE Trans.
  Autom. Control 62~(11) (2017) 5962--5969.
\newblock \href {https://doi.org/10.1109/TAC.2017.2699284}
  {\path{doi:10.1109/TAC.2017.2699284}}.

\bibitem{BrogliatoPolyakovEfimov2020}
B.~Brogliato, A.~Polyakov, D.~Efimov, The implicit discretization of the
  supertwisting sliding-mode control algorithm, IEEE Trans. Autom. Control
  65~(8) (2020) 3707--3713.
\newblock \href {https://doi.org/10.1109/TAC.2019.2953091}
  {\path{doi:10.1109/TAC.2019.2953091}}.

\bibitem{SeeberAndritsch2025}
R.~Seeber, B.~Andritsch, Proper implicit discretization of the super-twisting
  controller---without and with actuator saturation, Automatica 173 (2025)
  112027.
\newblock \href {https://doi.org/10.1016/j.automatica.2024.112027}
  {\path{doi:10.1016/j.automatica.2024.112027}}.

\bibitem{Levant1998}
A.~Levant, Robust exact differentiation via sliding mode technique, Automatica
  34~(3) (1998) 379--384.
\newblock \href {https://doi.org/10.1016/S0005-1098(97)00209-4}
  {\path{doi:10.1016/S0005-1098(97)00209-4}}.

\bibitem{LevantLivneYu2017}
A.~Levant, M.~Livne, X.~Yu, Sliding-mode-based differentiation and its
  application, IFAC-PapersOnLine 50~(1) (2017) 1699--1704.
\newblock \href {https://doi.org/10.1016/j.ifacol.2017.08.495}
  {\path{doi:10.1016/j.ifacol.2017.08.495}}.

\bibitem{SeeberHorn2018}
R.~Seeber, M.~Horn, Necessary and sufficient stability criterion for the
  super-twisting algorithm, in: 15th International Workshop on Variable
  Structure Systems (VSS), 2018, pp. 120--125.
\newblock \href {https://doi.org/10.1109/VSS.2018.8460445}
  {\path{doi:10.1109/VSS.2018.8460445}}.

\bibitem{Seeber2023}
R.~Seeber, Closed-form stability conditions and differentiation error bounds
  for {L}evant's arbitrary order robust exact differentiator, IFAC-PapersOnLine
  56~(2) (2023) 785--790.
\newblock \href {https://doi.org/10.1016/j.ifacol.2023.10.1661}
  {\path{doi:10.1016/j.ifacol.2023.10.1661}}.

\bibitem{Levant1993}
A.~Levant, Sliding order and sliding accuracy in sliding mode control, Int. J.
  Control 58~(6) (1993) 1247--1263.
\newblock \href {https://doi.org/10.1080/00207179308923053}
  {\path{doi:10.1080/00207179308923053}}.

\bibitem{PadenSastry1987}
B.~E. Paden, S.~S. Sastry, A calculus for computing {F}ilippov's differential
  inclusion with application to the variable structure control of robot
  manipulators, IEEE Trans. Circuits Syst. 34~(1) (1987) 73--82.
\newblock \href {https://doi.org/10.1109/TCS.1987.1086038}
  {\path{doi:10.1109/TCS.1987.1086038}}.

\end{thebibliography}
\end{document}